\pdfoutput=1
\documentclass[12pt]{article}
\usepackage[final,nolineno,single,nosparklines]{ncomms}

\newcommand{\papertitle}{Solar photovoltaic modules as optical sensors for lightning detection}
\title{\papertitle}

\author{Rafael~Barmak\affil{1,7},
        Hannes~Kohlmann\affil{1,2},
        Hamidreza~Karami\affil{8},
        Mario~Paolone\affil{3},
        Davide~Pavanello\affil{4},
        Dongshuai~Li\affil{5,6},
        Wolfgang~Schulz\affil{2},
        Francesco~Mondada\affil{7},
        Marcos~Rubinstein\affil{8}
        \& Farhad~Rachidi\affil{1,\corr}}

\affiliation{1}{EMC Lab, \'Ecole Polytechnique F\'ed\'erale de Lausanne (EPFL), Lausanne, Switzerland}
\affiliation{2}{OVE-ALDIS, Vienna, Austria}
\affiliation{3}{DESL, \'Ecole Polytechnique F\'ed\'erale de Lausanne (EPFL), Lausanne, Switzerland}
\affiliation{4}{HES-SO Valais-Wallis, Sion, Switzerland}
\affiliation{5}{Eindhoven University of Technology (TU/e), Eindhoven, Netherlands}
\affiliation{6}{Technical University of Denmark (DTU), Kongens Lyngby, Denmark}
\affiliation{7}{MOBOTS, \'Ecole Polytechnique F\'ed\'erale de Lausanne (EPFL), Lausanne, Switzerland}
\affiliation{8}{School of Engineering and Management Vaud, HES-SO University of Applied Sciences and Arts Western Switzerland, Switzerland}
\correspondence{farhad.rachidi@epfl.ch}

\begin{document}

\maketitle

\begin{abstract}
\noindent
Growing evidence indicates that human-driven environmental changes are
altering the frequency and distribution of lightning worldwide. Monitoring
this evolution requires sensing systems capable of capturing lightning
activity on a global scale. Here, we demonstrate that conventional solar
photovoltaic (PV) modules, already deployed in the billions for power
generation, can also serve as optical detectors of lightning flashes.
Laboratory experiments using controlled light pulses show that
monocrystalline silicon PV modules respond to optical transients lasting
about \qty{100}{\us}\ and are sensitive to light intensities comparable to those
produced by lightning return strokes. Field observations during active
thunderstorms further reveal distinct fast and slow optical components
consistent with natural lightning, validated against ground-based and
satellite lightning detection systems and a neuromorphic high-speed camera.
The module also resolves M-component pulses, which mark continuing currents,
a key ignition mechanism of lightning-caused wildfires and a major
contributor to infrastructure damage, and which operational lightning
location systems do not easily detect. These findings uncover an
unrecognized capability of PV modules to monitor atmospheric electrical
phenomena, suggesting that the global solar power infrastructure could serve
as a distributed, planetary-scale lightning sensing array complementing
existing observation systems.
\end{abstract}

\section{Introduction}
\begin{figure}[t]
  \centering
  \includegraphics[width=\textwidth]{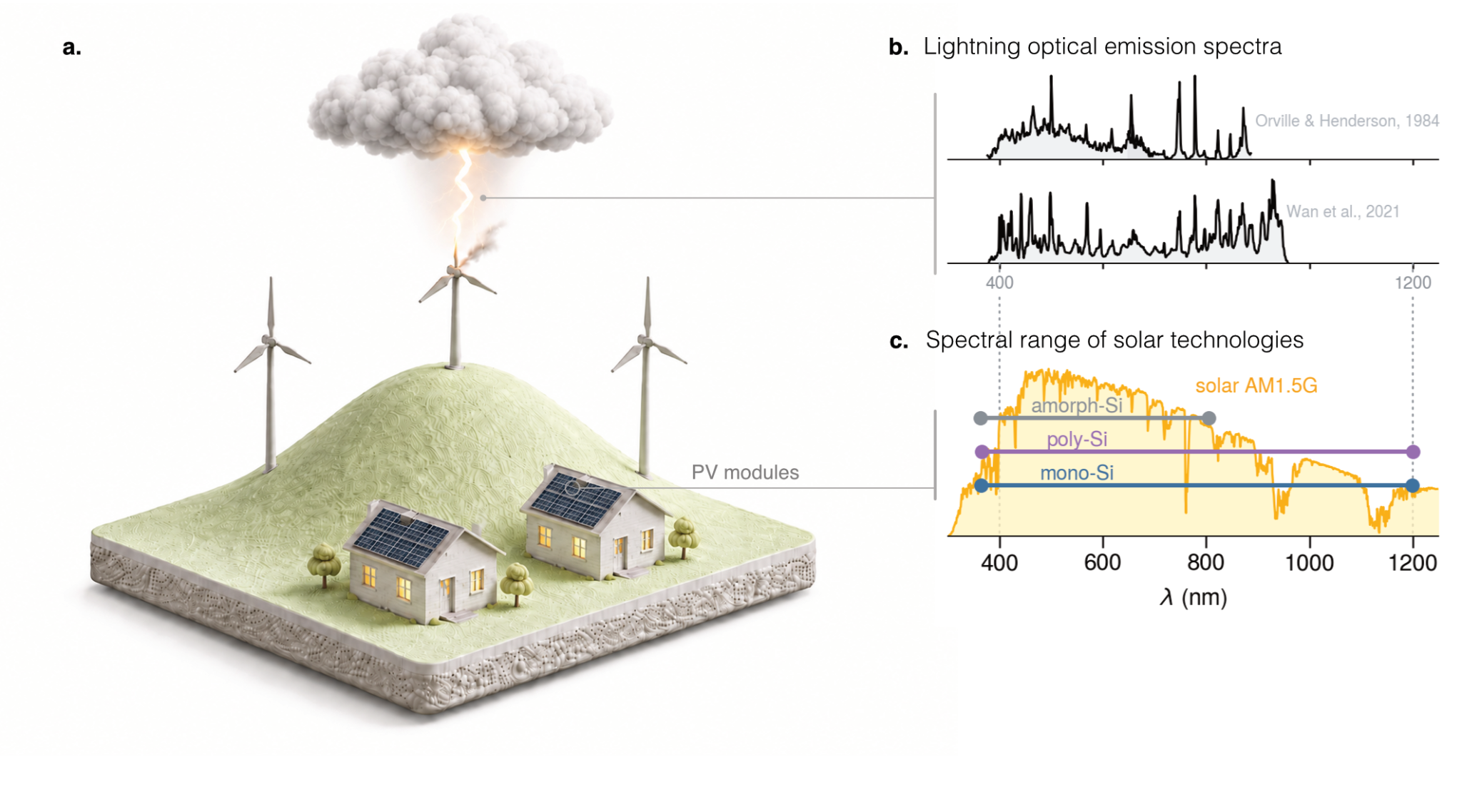}
  \caption{\figtitle{The concept of using solar photovoltaic (PV) modules,
    employed in power generation, as optical sensors for detecting lightning
    flashes.}
    \panel{a}Ubiquitous PV modules used for power generation can be
    opportunistically used to detect the light signal produced by lightning
    flashes.
    \panel{b}Examples of lightning emission spectra in the visible and
    near-infrared range. The upper trace is a \qtyrange{150}{300}{\ms} time-integrated
    spectrum recorded during a cloud-to-ground flash and is not resolved
    into individual lightning processes\cite{orville1984}. The lower trace
    corresponds to the initial stage of a first return stroke recorded with
    a microsecond exposure\cite{wan2021}.
    \panel{c}The spectral responsivity range of first-generation PV
    technologies (horizontal lines: amorph-Si~\symlinedot{asigrey},
    poly-Si~\symlinedot{polypurple}, mono-Si~\symlinedot{monoblue}; their vertical
    positions carry no meaning) compared with the solar spectrum AM1.5G
    (yellow~\symline{amyellow}, normalized to
    its peak).}
  \label{fig:concept}
\end{figure}

Anthropogenic activity has measurably altered Earth's climate\cite{jia2019}.
One such impact is the changing incidence of lightning. Increased lightning
activity has been associated with the expansion of urban
areas\cite{orville2001} and raised concentrations of air particulates and
pollution\cite{chowdhuri2020,thornton2017,yuan2011}. Furthermore, several
projections indicate that lightning strikes will become more frequent as
global temperatures rise\cite{romps2014} and atmospheric CO$_{2}$ levels
increase\cite{price2009,asfur2020}. Heightened electrical activity in the
atmosphere would also increase the likelihood of natural
wildfires\cite{fuquay1967,latham2001,perezinvernon2023}, damage to
infrastructure\cite{rachidi2008,shindo2018}, transportation
hazards\cite{uman2003}, and greater risks to livestock and human
life\cite{holle2023}. Monitoring this essential climate
variable\cite{aich2018,bozoki2023} relies largely on lightning location
systems (LLSs), which cover wide areas but detect only the impulsive radio
pulses of a flash, not the slower processes between and after them, such as
the M-components that mark continuing currents\cite{rakov2013,nag2015}.

Here we show that the photosensitive surface of solar photovoltaic (PV)
modules, originally designed for power generation, is capable of capturing
the fast luminous signal of lightning flashes (Fig.~\ref{fig:concept}a).
This approach offers important benefits. Firstly, PV modules possess
inherent self-powering capabilities, eliminating the need for external power
sources. Another advantage is the opportunistic use of ubiquitous PV
infrastructure, commonly found around any human settlement (from Antarctica
to Earth's orbit), and with an estimated number of operational modules
(i.e., sensors of opportunity) on the order of 4.5~billion units
(Supplementary Note~1). Despite these interesting advantages, large PV
modules are tailored to harvest the intense and slow-varying sunlight,
characteristics that can be drastically different from the light produced
by a lightning flash.

Lightning flashes emit electromagnetic radiation spanning across an
exceptionally broad spectrum, from sub-Hz frequencies up to X-rays and gamma
rays\cite{rakov2013}. During the return-stroke phase of a cloud-to-ground
(CG) event, whose peak current can exceed
\qty{100}{\kA}\cite{ishii2010,azadifar2019}, the ionized air forms a plasma channel
with temperatures reaching \qty{40000}{\K}\cite{walker2019,wan2021}. In this
phase, approximately 1\% of the dissipated energy is radiated in the form of
light in the visible spectrum\cite{connor1967,mackerras1973,borucki1984}
(Fig.~\ref{fig:concept}b). The bright flash from the return stroke can reach
optical radiant fluxes of $\qtyrange{2.3e9}{1.8e10}{\W}$%
\cite{guo1982,borucki1984,quick2013}. An observer standing \qty{10}{\km} from a
flash will be illuminated by an equivalent irradiance level of
$E_\mathrm{RS} = \qtyrange{1.8}{14.3}{\W\per\square\m}$, assuming the flash to be an isotropic
point source. The return-stroke light pulse is relatively fast, reaching its
peak luminosity after $\tau_\mathrm{rise}\approx 30$ to
\qty{100}{\us}\cite{krider1966,mackerras1973,guo1982}. This time is set mainly by
the upward growth of the luminous channel within the detector's field of
view\cite{quick2013}, rather than by the current front: light from a short
section of channel rises within a few microseconds\cite{jordan1983}. For
cloud-to-cloud or intra-cloud events, photons have to travel longer
distances within the cloud due to multiple scattering. As a consequence of
the longer optical path, the light signal is delayed and stretched in
time\cite{thomason1982,mach2005,luque2020}, rising to peak three to five
times more slowly than light from CG return strokes\cite{krider1966}.

Photovoltaic modules are designed to harvest the intense solar radiation
impinging on their photoactive surface. On Earth's surface, the irradiance
level is approximately $E_{\odot}\approx \qty{1000}{\W\per\square\m}$\ under the AM1.5G
spectrum\cite{wurfel2016}. Their response, however, is determined not only
by irradiance but also by spectral responsivity, which defines the
wavelength range over which incident photons generate charge carriers and
thereby induce a photocurrent\cite{wurfel2016}. For first-generation
monocrystalline and polycrystalline silicon solar cells, this effective
range typically spans \qtyrange{350}{1200}{\nm}\cite{witherell1970,boivin1986,martin1999}
(Fig.~\ref{fig:concept}c), substantially overlapping the visible and
near-infrared emission spectra of lightning
flashes\cite{orville1984,wan2021} (Fig.~\ref{fig:concept}b,c). This overlap
provides a physical basis for using silicon PV modules as lightning sensors.
Whether conventional power-generating modules can do so in practice,
however, depends on two technical considerations: the ability of the
comparatively weak irradiance produced by distant lightning
($E_\mathrm{RS}\ll E_{\odot}$) to generate a measurable electrical signal,
and the ability of large-area modules to respond to the fast optical
transients produced by lightning despite their non-negligible
capacitance\cite{witherell1970,merhej2010}.

In this study, we systematically evaluate these constraints and demonstrate
that power-generating solar modules can be repurposed as lightning sensors.
We first demonstrate that a 115-W monocrystalline silicon PV module is
sensitive to optical signals from high-power LEDs emulating the duration and
irradiance of natural lightning. After confirming the module's
responsiveness to fast optical transients, we developed an autonomous system
that records the voltage of a module installed outdoors, sampling it at
\qty{100}{\kSps} and time-stamping each record with a GNSS-disciplined clock (see
Methods). Over approximately two years, the PV module was exposed to
thunderstorms in the Lake Geneva region, capturing 1073 PV records during 20
storm days. The module detected not only the bright, fast optical signal of
lightning return strokes, but also the slower, less intense light variations
of M-components, which mark continuing currents. The latter capability is
significant because spaceborne optical sensors capture continuing currents
only partially\cite{fairman2022,ding2024,roncancio2024} and neither the
electromagnetic sensors used by wide-coverage lightning location systems
(LLSs), nor short-range Lightning Mapping Arrays (LMAs), measure the
continuing current itself\cite{azadifar2016,perezinvernon2023,roncancio2024}.
Current LLSs also fail to detect a substantial fraction of upward flashes,
as many of these events are not accompanied by return
strokes\cite{azadifar2016}. Together, these findings demonstrate that
widespread solar infrastructure can complement existing lightning detection
networks, improving storm monitoring and early warning capabilities.

\section{Results}

Before conducting field measurements during natural thunderstorms, we
designed a laboratory experiment to assess how a photovoltaic (PV) module,
originally intended to harness high-intensity and slowly varying solar
irradiance, responds to rapid optical transients. Controlled tests emulating
lightning optical pulses confirmed that monocrystalline silicon modules are
sensitive to optical pulses of about \qty{100}{\us}, comparable to those produced by
lightning (see Supplementary Note~2). These results established the
feasibility of optically detecting atmospheric discharges with PV modules
and motivated subsequent field observations, in which PV measurements were
evaluated against independent observations from the ALDIS/BLIDS lightning
location system, the Lightning Imager onboard the MTG satellite, and a
high-speed event camera. Together, these complementary datasets enabled us
to assess the capability of PV modules to capture both the fast optical
transients associated with return strokes and the slower optical emissions
produced by continuing currents and M-components and other slow processes.

\subsection{Detection of return strokes and cloud pulses}

As the most optically intense phase of a lightning flash, the return stroke
is expected to be the component most readily detected by a photovoltaic (PV)
module. Establishing PV modules as lightning sensors requires addressing two
questions. First, does the module's electrical response originate from the
optical emissions related with the components of a flash rather than from
the inducing effects of the intense electromagnetic fields radiated by a
nearby discharge? Second, are the events detected by the module
independently corroborated by an established lightning detection network?
We address the first question with a co-located neuromorphic event-based
camera and the second with the ALDIS/BLIDS lightning location system.

\begin{figure}[htbp]
  \centering
  \includegraphics[width=120mm]{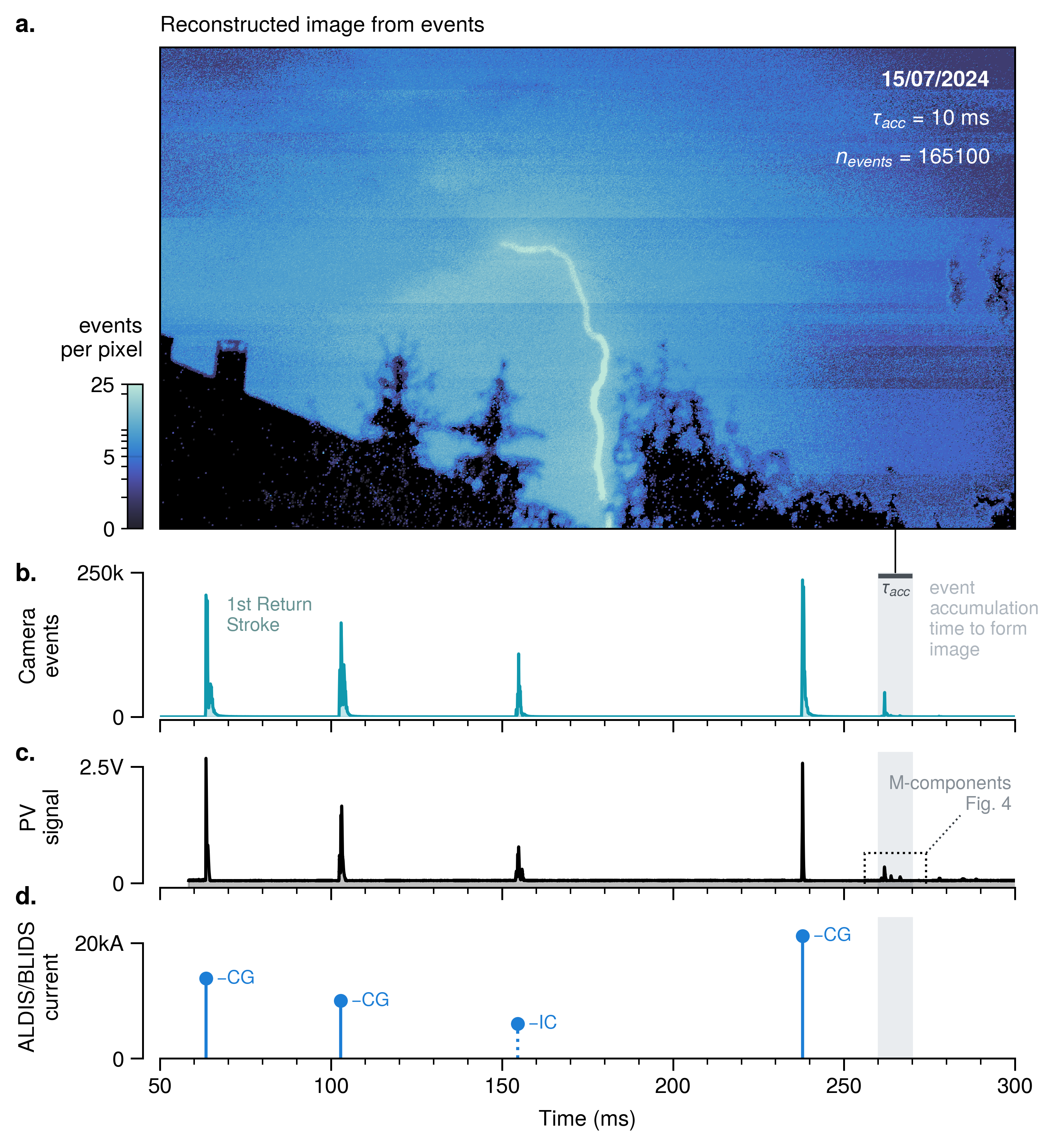}
  \caption{\figtitle{A solar photovoltaic module captures the optical
    signature of a lightning flash.}
    \panel{a}Event-camera image of the flash (15/07/2024), reconstructed as
    a 2D event-count map of optical events per pixel over an accumulation
    period $\tau_\mathrm{acc} = \qty{10}{\ms}$ starting at $t = \qty{260}{\ms}$, with
    logarithmic normalization; see Supplementary Movie~1 for the full
    sequence.
    \panel{b}Optical event rate (100-\unit{\us} bins); the grey band marks
    the $\tau_\mathrm{acc}$ window of (a).
    \panel{c}Corresponding PV-module signal, time-aligned to (b) on the
    first return-stroke peak ($\delta t = \qty{58.4}{\ms}$); the dotted box marks a
    slow process detailed in Fig.~\ref{fig:m-components}.
    \panel{d}Events detected by the ALDIS/BLIDS network within \qty{60}{\km} of
    the module (\symCG: cloud-to-ground $-$CG; \symIC: intracloud $-$IC).}
  \label{fig:return-stroke}
\end{figure}

\begin{figure}[htbp]
  \centering
  \includegraphics[width=\textwidth]{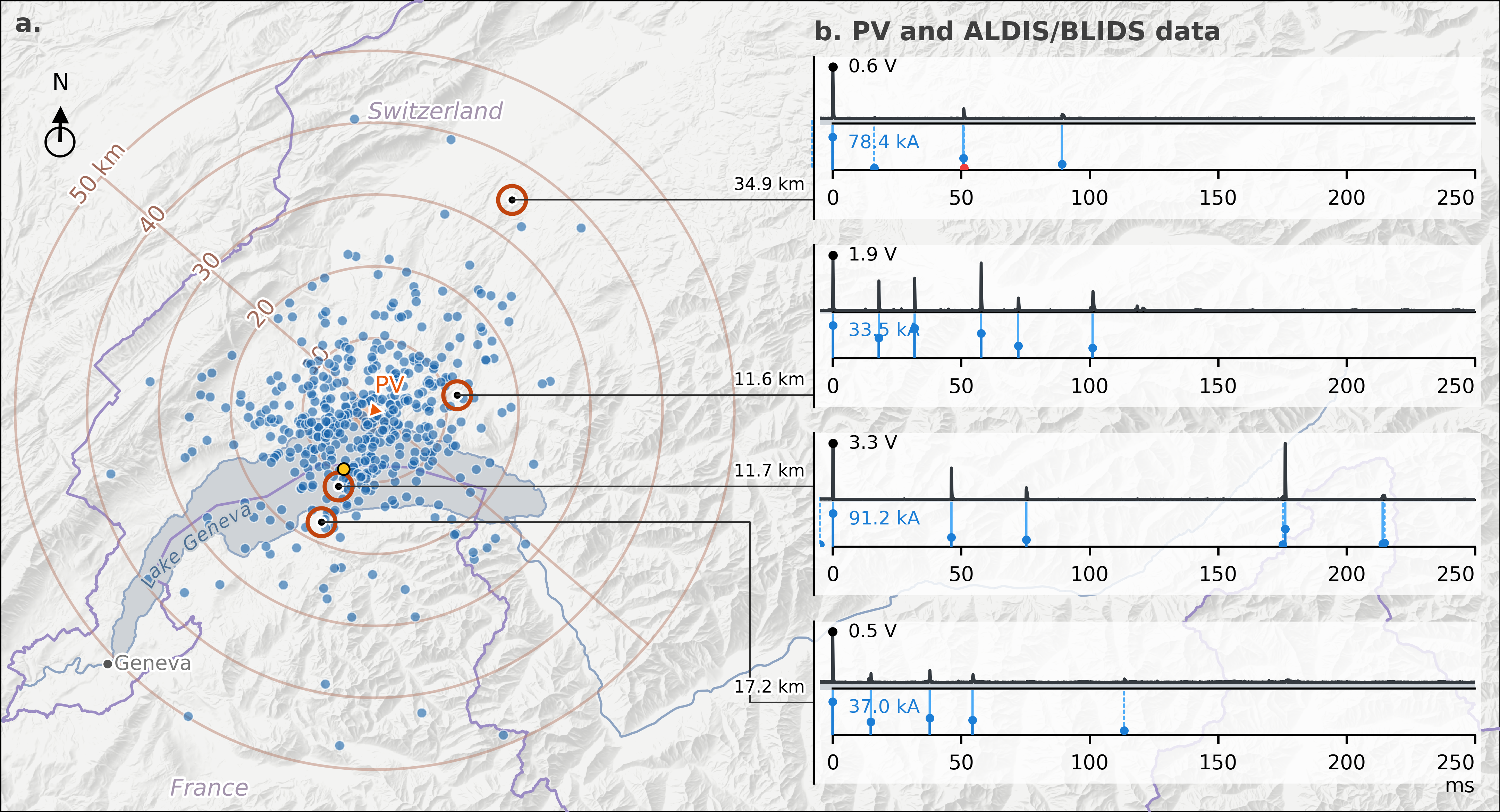}
  \caption{\figtitle{Simultaneous detection of lightning flashes by a
    photovoltaic module and a lightning location system.}
    \panel{a}Locations of the 1283 ALDIS/BLIDS events captured by the PV
    module within \qty{60}{\km} (1283 events from 524 flashes; 20 thunderstorm
    days, 2023--2024). Each dot~\symdot{recblue} is one PV record (491 records) at the median
    position of its captured LLS events; a record can contain more than one
    flash. The yellow dot (\symdot{ncyellow}) marks the flash of
    Fig.~\ref{fig:return-stroke}. Orange concentric circles~\symcirc{ncorange} mark \qty{10}{\km}
    range intervals from the module (\symtri{ncorange}).
    \panel{b}Four representative co-detections. Each panel pairs the PV
    voltage record (black~\symline{black}) with the co-occurring ALDIS/BLIDS events (blue)
    drawn as vertical bars of height proportional to the absolute peak
    current ($-$CG: \symCG{} / $-$IC: \symIC). The red dot at \qty{51}{\ms} (top panel~%
    \symdot{ncred}) is a relatively weak (\qty{+5.0}{\kA}) IC pulse. The labels give
    the peak voltage (black) and peak current (blue) of the first return
    stroke. All ALDIS/BLIDS timestamps are shifted by \qty{+5.4}{\ms} to correct the
    systematic PV--ALDIS/BLIDS timing offset (see Methods). Map relief: U-Net
    shading\cite{farmakis2024} (model trained on Swisstopo swissALTI3D)
    applied to the Copernicus DEM GLO-30.}
  \label{fig:map}
\end{figure}

To confirm the optical origin of the signal, we deployed a neuromorphic
event-based camera (see Methods for the details on recording events and the
definition of an event based on the recorded series of PV signal transients)
in close proximity to the module, allowing the components of the same
flashes to be recorded simultaneously by two sensors based on entirely
different operating principles. Figure~\ref{fig:return-stroke} shows a flash
recorded on 15 July 2024, located by ALDIS/BLIDS about \qty{9}{\km} S-SW of the
module over Lake Geneva (yellow dot~\symdot{ncyellow} in Fig.~\ref{fig:map}a), and captured
concurrently by both systems (a second flash, recorded on 25 June 2024, is
shown in Supplementary Fig.~3). Integrating the camera events at each pixel
over a fixed accumulation interval ($\tau_\mathrm{acc}$) reconstructs an
image of the luminous channel (Fig.~\ref{fig:return-stroke}a), whereas
binning the same events into 100-\unit{\us} intervals yields the optical time
profile of the flash (Fig.~\ref{fig:return-stroke}b). The corresponding PV
module voltage is shown in Fig.~\ref{fig:return-stroke}c. Each impulsive
return stroke appears as a sharp, time-aligned spike in both records after
bringing the two time series onto a common time base by matching their first
return-stroke peak ($\delta t = \qty{58.4}{\ms}$). The observation that both
instruments reproduce the same sequence of return strokes, while the camera
additionally reconstructs the spatially resolved luminous channel, therefore
indicates that the PV response is driven by the optical emission of the
flash. This conclusion is further supported by a simple control experiment.
During a period of intense lightning activity, covering the module's
photoactive surface with an opaque black cloth completely suppressed the
measured response. The PV signal is also not electromagnetic pickup in the
wiring. Light raises the module output whatever the stroke polarity, whereas
a field-coupled transient reverses sign with it, and the single-supply
readout clips negative excursions within about \qty{10}{\mV} of the dark level, so
positive CG strokes would largely be missed. Instead, they were captured as
often as negative ones (91.4\% of 105 against 92.5\% of 549 within \qty{60}{\km}),
with PV peaks as large for a given peak current and distance.

Having established the optical origin of the signal, we next compare the
solar module detection with ALDIS/BLIDS LLS, a network of ground-based
sensors that is part of the EUCLID network\cite{schulz2016}, and currently
covers 10 countries in Europe\cite{schatz2026}. The module generates
triggered voltage records of \qtyrange{0.5}{1.2}{\s} (hereafter, PV records; see Methods
for the definition), whereas ALDIS/BLIDS locates individual VLF/LF events
(hereafter, LLS events), classifies them as cloud-to-ground (CG) return
strokes or intracloud (IC) pulses, and groups them into flashes. Since PV
records and LLS-based flash data are not equivalent units, the comparison
was made event by event, with the LLS data as the reference: for each
located LLS event, we assessed whether the module registered it. Across the
campaign, the PV system acquired 1073 records on 20 thunderstorm days which
occurred in 2023 and 2024. The acquisition system was armed continuously and
opened a record whenever the PV signal crossed its trigger level (see
Methods), so only LLS events falling inside a PV record were used for
comparison: 1584 of the 45,109 LLS events located within \qty{60}{\km} of the
station. Most of the others did not deliver enough light at the module to
reach the trigger level. They were largely distant or in-cloud. The
\qtyrange{30}{60}{\km} ring, which covers three-quarters of the area within \qty{60}{\km},
holds 72\% of them, and 82\% were IC pulses. Accordingly, the share of LLS
events falling inside a record drops from 35\% within \qty{10}{\km} to 0.45\% at
\qtyrange{30}{60}{\km} (Supplementary Fig.~4b).

Each of these 1584 LLS events was registered onto the PV clock and tested
for coincidence with a peak of the PV waveform to within $\pm\qty{1}{\ms}$ (see
Methods). By this criterion, 1283 of them coincided with a PV peak, with a
median timing residual of \qty{0.14}{\ms}. After correcting for chance coincidence,
measured by displacing the LLS catalogue in time (see Methods), the module
captured 78.8\% of the LLS events (95\% CI 73.8--84.3\%): 91.8\% of the 654
CG return strokes and 69.2\% of the 930 IC pulses (Supplementary Table~1).
The captured LLS events belong to 524 LLS-defined flashes, which coincided
with 491 PV records (Fig.~\ref{fig:map}a). Capture also decreased with
distance. For CG return strokes, the chance-corrected capture remained above
90\% within ${\sim}\qty{25}{\km}$, fell to 78\% at \qtyrange{25}{30}{\km} and to 61\% at
\qtyrange{30}{40}{\km} (Supplementary Fig.~4a shows the uncorrected fractions). These
capture fractions refer only to LLS events falling inside a PV record: they
characterise the optical sensitivity of the module, not the performance of
the LLS. Records without a located LLS event are not interpreted here.

The four curated co-detections in Fig.~\ref{fig:map}b illustrate the
correlated PV and ALDIS/BLIDS data in greater detail. Beneath each PV
voltage trace, the corresponding ALDIS/BLIDS events are plotted as vertical
bars at their reported occurrence times, with height proportional to the
estimated peak current, while line style distinguishes CG return strokes
(solid~\symline{black}) from IC pulses (dotted~\symdotted{black}), and color gives polarity. Bar heights
should not be expected to scale with the PV voltage. The LLS network infers
the peak current from the measured radiation fields, corrected for distance,
whereas the PV voltage records the light that reaches the module without any
such correction: it falls with distance, is weaker for sources behind the
panel and depends on scattering in the cloud, and the readout saturates at
\qty{3.3}{\V}. The PV signal is therefore a relative measure of luminosity, not of
current (see Discussion). Notably, the module also detected lightning
located behind the plane of its photoactive surface (the module was mounted
almost vertically, facing southwest; see Methods). For instance, in the top example of Fig.~\ref{fig:map}b, all
associated pulses originated from the rear side of the module, at a median
distance of \qty{34.9}{\km}.

\subsection{Detection of M-components}

M-components are transient enhancements in channel luminosity and current
superimposed on an ongoing continuing current\cite{malan1937,jordan1995},
and constitute a distinct mode of charge transfer to ground, alongside the
leader/return-stroke sequence and the continuing current
itself\cite{rakov2001}. Unlike return strokes, M-components develop in a
channel that remains conductive and connected to ground, producing more
symmetric and slowly varying waveforms, with optical rise and fall times of
the order of tens to a few hundred
microseconds\cite{jordan1995,thottappillil1995}. Because M-components occur
only in channels already carrying continuing current, their optical
re-illuminations provide useful markers of sustained channel activity, even
when the steady emission associated with the underlying CC is weak or
approaches the detection threshold. In the following, we investigate whether
these characteristic re-illuminations can be resolved by a PV module.

\begin{figure}[H]
  \centering
  \includegraphics[width=\textwidth]{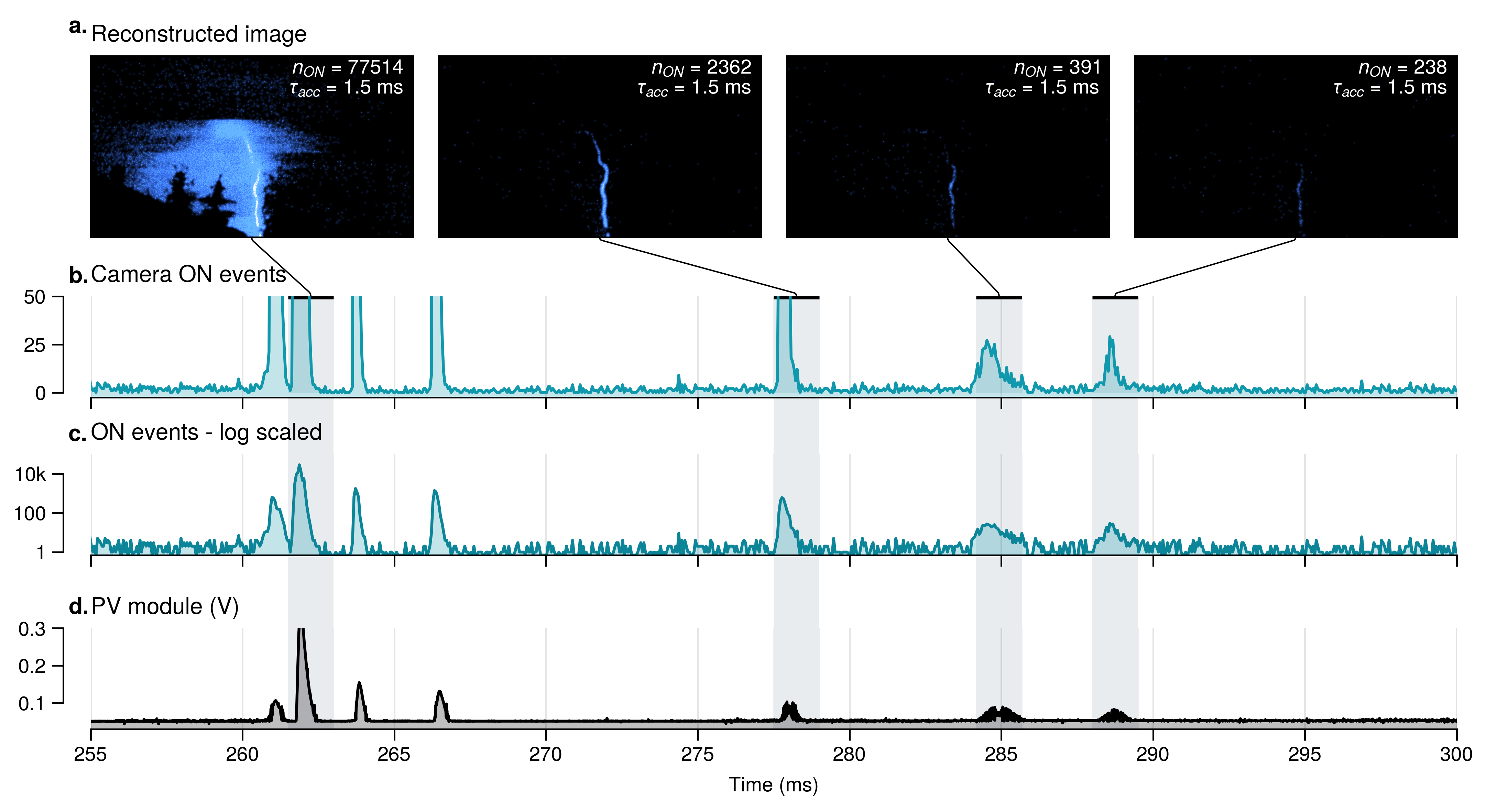}
  \caption{\figtitle{Optical detection of M-components by an event-based
    camera and a photovoltaic module.}
    Data correspond to the final \qty{45}{\ms} (\qtyrange{255}{300}{\ms}) of the flash in
    Fig.~\ref{fig:return-stroke}, comprising the final return stroke at
    $t \approx \qty{262}{\ms}$, two re-illuminations of the channel at
    $t \approx 263.8$ and \qty{266.5}{\ms}, and three later re-illuminations at
    $t \approx 277.5$, 284.2, and \qty{288.0}{\ms} (gray highlights).
    \panel{a}Images reconstructed from ON events (brightness increases)
    recorded by the neuromorphic camera, showing the optical evolution of
    the channel after the return stroke (accumulation window
    $\tau_\mathrm{acc} = \qty{1.5}{\ms}$). Brightness follows the local event
    density (Gaussian smoothing, $\sigma = 3$ pixels), so the channel glows
    and isolated events stay faint. White pixels have $\geq 2$ events.
    \panel{b}Temporal profile of camera ON events binned at \qty{50}{\us}.
    The $y$-axis is truncated at 50 events to resolve the smaller
    re-illumination peaks against the much brighter return-stroke signal.
    Gray shading marks the accumulation windows of the four images in (a).
    \panel{c}Same data on a logarithmic $y$-axis, emphasising the low-count
    emission during the re-illuminations. OFF events (brightness decreases)
    are omitted.
    \panel{d}Corresponding PV-module voltage, exhibiting peaks coincident
    with each re-illumination resolved by the camera. See Supplementary
    Movie~1.}
  \label{fig:m-components}
\end{figure}

Figure~\ref{fig:m-components} shows the final \qty{45}{\ms} of the flash from
Fig.~\ref{fig:return-stroke}\pvflash{} (about \qty{9}{\km} from the module; yellow dot~%
\symdot{ncyellow}{} in Fig.~\ref{fig:map}a), in which a sequence of M-components
was simultaneously recorded by the neuromorphic camera
(Fig.~\ref{fig:m-components}a--c) and the PV module
(Fig.~\ref{fig:m-components}d). The flash's final return stroke, at
$t \approx \qty{262}{\ms}$, appears as a sharp spike in both the camera event count
and the PV-module voltage. This impulse followed the largest stroke of the
record ($t \approx \qty{238}{\ms}$, see Fig.~\ref{fig:return-stroke}c) after only
\qty{24}{\ms}, matching the pattern reported for subsequent strokes that initiate
long continuing currents: relatively low-amplitude strokes\cite{saba2006},
after short interstroke intervals, following a relatively large
stroke\cite{rakov1994}. Five re-illuminations of the same channel follow,
each resolved by both sensors: two within \qty{5}{\ms} of the stroke
($t \approx 263.8$ and \qty{266.5}{\ms}) and three more at intervals of a few
milliseconds, consistent with the M-components timescales reported in
high-speed optical observations\cite{campos2007,campos2009}. Their sequence
also matches M-components measured at the channel base of triggered
lightning, where the first almost always occurs within \qty{4}{\ms} of the return
stroke and the early ones are faster and more closely spaced than later
ones\cite{thottappillil1995}. Because M-components are transient
enhancements in channel luminosity superimposed on an ongoing continuing
current\cite{jordan1995,campos2009}, their presence indicates that a
continuing current sustained the channel for at least \qty{27}{\ms} after the
stroke, even though the steady, low-intensity CC emission itself remains
close to the detection floor of both sensors. The close agreement between
the two independent sensors confirms that the PV module resolves not only
impulsive return strokes but also the faint optical signatures of slow
processes, precisely the low-luminosity features that conventional lightning
location systems struggle to detect\cite{nag2015,perezinvernon2023}.

\subsection{Slow processes and continuing-current candidates}

\begin{figure}[t]
  \centering
  \includegraphics[width=\textwidth]{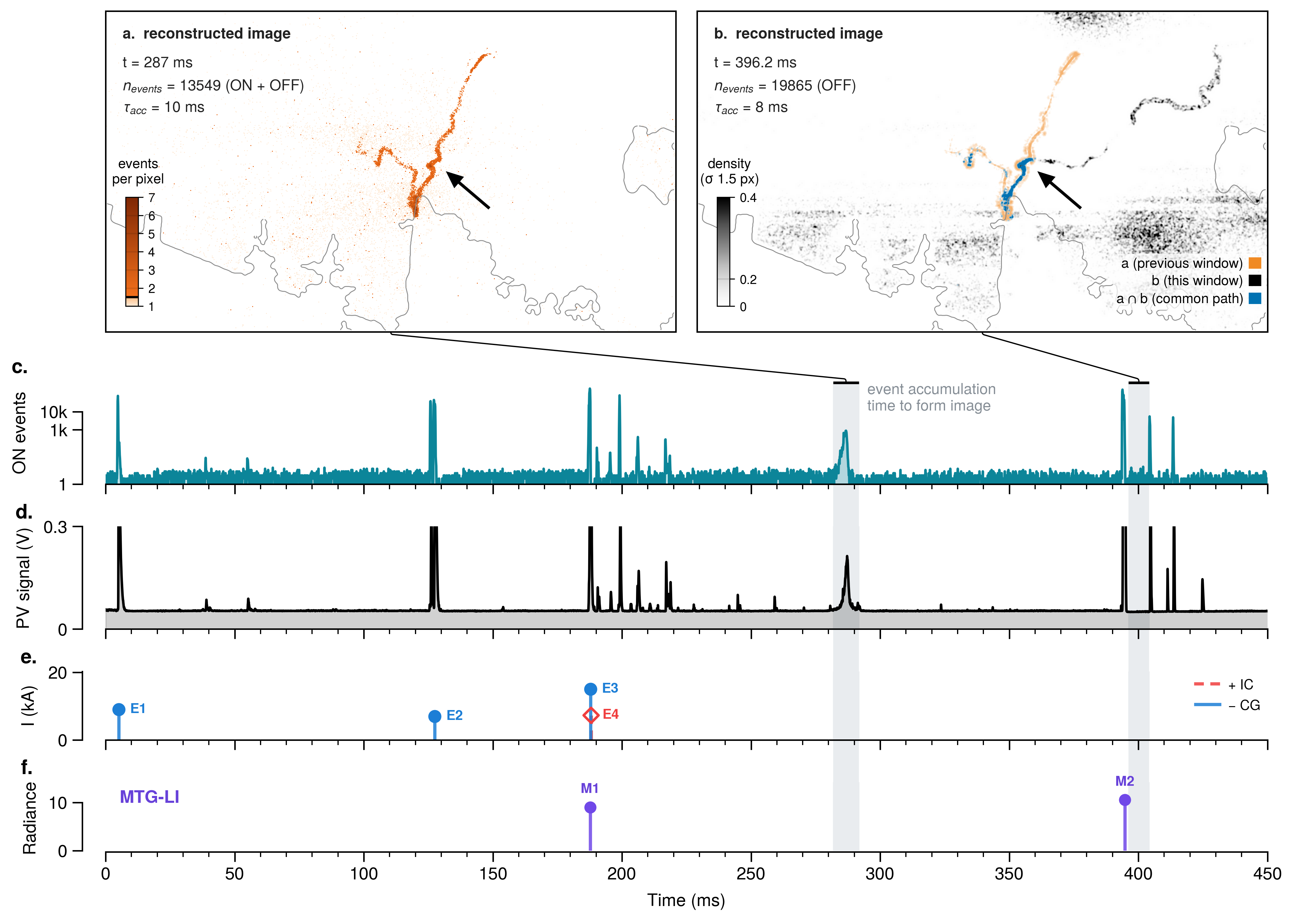}
  \caption{\figtitle{A PV module detects a slow process missed by radio and
    satellite instruments.}
    Flash on 15 July 2024, 17:24:06 UTC.
    \panel{a, b}Event-camera images reconstructed by accumulating events
    over $\tau_\mathrm{acc} = \qty{10}{\ms}$ centered at $t = \qty{287}{\ms}$ (a)
    and over \qty{8}{\ms} starting at $t = \qty{396.2}{\ms}$ (b), on the
    PV-module clock.
    \panel{a}All events, both ON (brightness increase) and OFF (brightness
    decrease), are coloured by the number of events
    recorded per pixel with a non-linear orange scale that stays faint up to
    one event and saturates above it, so the discharge channel stands out
    from the diffuse cloud illumination.
    \panel{b}During the \qty{395}{\ms} pulse the event rate reached the sensor's
    rated readout capacity ($1.066\times10^{9}$ events\,s$^{-1}$), so pixel
    rows were read out in bursts and an image of the pulse itself shows
    horizontal readout bands. Panel (b) therefore shows only OFF events.
    These are drawn as density (Gaussian, $\sigma = 1.5$ pixels) on a grey
    scale with $\gamma = 2$. The channel of (a) is drawn underneath in
    orange, and where the two coincide the OFF events are drawn in blue
    ($a \cap b$). Black arrows mark the same image location, where the
    channel of (b) joins the lower part of the channel of (a). OFF events,
    emitted as the scene darkens after each pulse, are omitted so that the
    camera peaks can be better compared with the PV pulses in (d).
    \panel{c}Camera ON-event rate (\qty{100}{\us} bins, log scale); grey
    bands mark the two accumulation windows.
    \panel{d}PV-module photovoltaic signal (linear, $y$-axis capped to
    emphasise low-amplitude features).
    \panel{e}ALDIS/BLIDS events: $-$CG return strokes (E1--E3) and a $+$IC pulse (E4).
    \panel{f}MTG-LI optical radiance. See Supplementary Movie~2 and
    Supplementary Note~5.}
  \label{fig:slow}
\end{figure}

In addition to fast optical transients associated with return strokes,
lightning flashes often include slower processes such as continuing currents
(CCs). These processes can persist for tens to hundreds of milliseconds and
are responsible for substantial charge transfer within the
flash\cite{cummer2003,kohlmann2022}. Detecting CCs is particularly important
because they are considered a key ignition mechanism of lightning-caused
wildfires\cite{latham2001,perezinvernon2023} and a major cause of damage to
wind turbine blades\cite{yasuda2012}. Although continuing currents can be
inferred from the waveforms of very close range electric-field, or sensitive
ULF magnetic field measurements due to their characteristic waveform
profiles\cite{cummer2003,kohlmann2022}, a ground-truth continuing current
can only be inferred from direct current measurements or its optical
signatures. We examine two kinds of records in which such an inference can
be tested: a flash with a slow pulse that neither ALDIS/BLIDS nor MTG-LI
reported (Fig.~\ref{fig:slow}), and flashes with long-lasting light after a
positive stroke.

To investigate the capability of the optical sensors to capture such slow
lightning processes, we examined a second flash from the same storm on
15 July 2024, using simultaneous observations from the PV module and event
camera together with independent measurements from the Meteosat Third
Generation Lightning Imager (MTG-LI)\cite{holmlund2021} and the ALDIS/BLIDS
lightning location network. This flash occurred at 17:24:06 UTC, \qty{48}{\s} after
the flash in Figs.~\ref{fig:return-stroke} and~\ref{fig:m-components}, and
ALDIS/BLIDS located its three negative return strokes about \qty{11}{\km} south of
the PV module (Fig.~\ref{fig:slow}e, Supplementary Fig.~6).
Figure~\ref{fig:slow} shows a luminous process between 281 and \qty{289}{\ms},
peaking \qty{99}{\ms} after the third located return stroke ($t = \qty{188}{\ms}$). The
event camera recorded a channel segment, about 25\textdegree{} west of the
located strokes, that brightened only in this interval
(Fig.~\ref{fig:slow}a), and the PV module registered a pulse peaking at
\qty{287}{\ms}. No LLS event of any type (IC or CG) and no MTG-LI event fell
within this interval (gray band in Fig.~\ref{fig:slow}e,f). More than \qty{100}{\ms} later, a highly impulsive optical event occurred
at \qty{395}{\ms} (Fig.~\ref{fig:slow}b), producing strong responses in both
ground-based optical sensors (PV and event camera) and an MTG-LI detection,
but again no LLS detection. As this light faded, the event camera recorded
the channel it had lit: it enters the field of view from the upper right,
joins the channel lit at \qty{287}{\ms} and follows its lower part
(Fig.~\ref{fig:slow}b).

The \qty{287}{\ms} pulse did not have the optical signature of a return stroke: it
rose in \qty{2}{\ms}\pvrise{p287}, four times more slowly than the located return strokes of
this flash (\qty{0.5}{\ms}\pvrise{s188}), and unlike them it did not saturate the event-camera
readout. The camera recorded no channel at that position before \qty{281}{\ms}. The
channel then appeared from the bottom up in three steps: faint light just
above the trees from \qty{281}{\ms}, the lower three-quarters at \qty{284.2}{\ms} and the
whole visible channel at \qty{285.7}{\ms} (Supplementary Movie~2). During the second
step the upper part stayed dark, although the third step shows it was bright
enough to be seen. A wave entering the channel from the cloud, as in an
M-component\cite{jordan1995,rakov2001}, would not light the lower part
alone. The sequence is more readily explained by a channel developing
upward, such as the leader of an upward flash from a tall object triggered
by the preceding strokes\cite{warner2012}, followed by a pulse on its
initial continuous current, the steady current that an upward flash carries
before any return stroke. This interpretation cannot be confirmed: the
camera records only changes in brightness, so a faint channel already in
place cannot be excluded, and the lower end of the channel, which would show
whether and where it met the ground, is hidden behind foreground structures
and vegetation (outlined in Fig.~\ref{fig:slow}a,b). ALDIS/BLIDS and MTG-LI
reported nothing at this time, consistent with the low-amplitude peak
currents of M-component and initial-continuous-current pulses, typically
hundreds of amperes for this latter\cite{thottappillil1995,miki2006}.

The \qty{395}{\ms} pulse, by contrast, had the optical signature of a return
stroke: it rose in \qty{0.16}{\ms}, faster than the located return strokes, was the
brightest optical signal of the flash, and saturated the event-camera
readout, and the channel it lit joined the lower part of the \qty{287}{\ms} channel
(Fig.~\ref{fig:slow}b). Yet, ALDIS/BLIDS located no stroke at that time.
Whether the \qty{287}{\ms} channel was still carrying current when this pulse
arrived cannot be confirmed, because the event camera responds only to
changes in brightness\cite{pedersen2026} and weak steady light falls below the PV detection
threshold.

Long-lasting light after positive return strokes provides a second test.
Among similarly bright strokes within \qty{20}{\km}, 21\% of the positive ones were
followed by at least \qty{12}{\ms} of uninterrupted light, against 1.5\% of the
negative ones (Fisher's exact test, $p = 4\times10^{-4}$; Supplementary
Note~6 and Supplementary Fig.~7). Positive strokes are typically followed by
continuing currents but are also accompanied by extensive in-cloud
discharges\cite{rakov2003bams}, so their long-lasting light may come from
either source. Optical emissions of similar duration follow 27\% of the
in-cloud flashes in our records, and a single PV module cannot distinguish.
A field-change antenna installed beside the module could
provide the missing evidence of ground contact: a continuing current lowers
charge to ground and produces a slow electric-field ramp that begins at the
time of a located return stroke\cite{rakov1990}. Single-station records at
\qtyrange{5}{40}{\km} have been used to estimate the charge transferred by
continuing currents\cite{kohlmann2022}.

\section{Discussion}

This study demonstrates that photovoltaic modules, devices designed
exclusively for solar energy harvesting, have an unrecognized ability to
detect the optical emissions from natural lightning flashes. The module we
tested is of the most common type: monocrystalline silicon PV modules, the
leading variant of the silicon technology that accounts for 97\% of global
module production\cite{wagner2026}. It responded to return strokes, to the
brief channel re-illuminations of M-components and to long-lasting
luminosity, much of it from in-cloud discharges (see ``Slow processes and
continuing-current candidates''). Coincident detection by a neuromorphic
event-based camera confirms that these signals are optical, ruling out
electromagnetic coupling or instrumental artefacts. Across the full campaign
this correspondence is quantitative rather than anecdotal: whenever the
system was recording, the module captured 79\% of the ALDIS/BLIDS events
located within \qty{60}{\km} while it was recording (after correction for chance
coincidence), and in particular 92\% of CG return strokes. As noted above,
these data should not be interpreted as an assessment of the performance of
the ALDIS/BLIDS network.

Two properties explain this sensitivity. First, silicon's responsivity
overlaps the lightning spectrum. Second, the module is fast enough to
separate pulses of a flash: despite its capacitance, its response has a time
constant $\tau_\mathrm{PV} \leq \qty{80}{\us}$\ (Methods), short compared with the
milliseconds that separate return strokes and re-illuminations, although it
lengthens their fastest edges. Like the photoelectric detectors used to
characterise lightning\cite{krider1966,guo1982,quick2013}, the PV module
needs only voltage sensing and digitisation, but it works unmodified,
without optics or filters. Lightning location systems such as ALDIS/BLIDS
locate impulsive processes and estimate their peak
currents\cite{rakov2013,nag2015}, but they do not record the luminous phase
between and after those pulses. The module records exactly that, including
channel re-illuminations that the network did not locate (see ``Detection of
M-components''). Because PV pulse times and ALDIS/BLIDS stroke times agree to within
\qty{0.14}{\ms} (median), each optical pulse can be matched to its located
stroke, adding the
duration of its luminous phase to the stroke's position and peak current.

The module also resolves M-components, which occur only during continuing
currents (see ``Detection of M-components''), the process responsible for
most thermally driven lightning
damage\cite{latham2001,rakov2003book,perezinvernon2023}, and precisely the
phase that existing electromagnetic and spaceborne networks detect least
reliably\cite{fairman2022,ding2024}. The PV voltage is a relative,
uncalibrated measure of luminosity. It gives the presence, timing and a
lower bound on the duration of M-component activity, not its amplitude or
current, and long-lasting light alone does not establish a continuing current
(see ``Slow processes and continuing-current candidates''). Relating
PV amplitude to radiance and current will require calibration against a
reference photometer, triggered-lightning or instrumented
towers\cite{rakov2003book}.

The main limitation is range: inverse-square attenuation and typical
return-stroke optical power\cite{guo1982,quick2013} restrict useful
observations to within about \qtyrange{25}{30}{\km}, so a PV-based network would rely on
density rather than reach. A single module provides timing but no position;
locating a source requires several modules or fusion with a lightning
location system. Our results come from one monocrystalline module at one
site, operated across a fixed load. Other cell technologies, orientations
and climates, and reading the signal behind the inverter of a grid-connected
installation, remain to be tested. Saturation, the blind interval after the
brightest flashes and the fixed trigger belong to our readout, not to the
module, and a dedicated design removes them.

Beyond demonstrating a new lightning sensing technique, our results show
that one of the world's most widespread technological infrastructures
harbors an untapped capability for atmospheric observation. The rapid global
expansion of photovoltaic installations has created a latent sensor network
already deployed on rooftops, solar farms, and open terrain with largely
unobstructed views of the sky across diverse geographic and climatic
regions. Fitted with a simple, low-cost device, these energy-generation
systems could be opportunistically repurposed as optical lightning sensors
to complement established lightning detection networks\cite{nag2015},
particularly for optical phenomena that radio-frequency techniques detect
less reliably. The benefit would be greatest in remote regions, where
ground-based detection relies on long-range networks with lower detection
efficiency and location accuracy\cite{nag2015}, low-Earth orbit imagers view
a given location only briefly, and geostationary imagers cover only part of
the globe\cite{holmlund2021}; there, the PV installations already present
could provide continuous, local lightning detection within a few tens of
kilometers. As climate change is projected to alter lightning activity and
its societal impacts, transforming billions of photovoltaic modules into a
globally distributed optical sensing network offers a scalable and
cost-effective way to expand observations of Earth's electrical atmosphere.

\section{Methods}

The data and results presented here were collected during a two-year field
campaign in which a photovoltaic (PV) module recorded lightning events in
2023 and 2024. Over the course of the campaign, the system collected 1073
records across 20 storm days (16 in 2023 and 4 in 2024). The PV acquisition
ran continuously and unattended; only the event camera was operated
manually. Two outages overlapped storm days (\qty{1.25}{\hour} on 11 July 2023;
22:00--23:40 UTC on 29 June 2024), together containing about 3,400 of the
45,109 LLS events. The PV module was mounted almost vertically on a balcony in Lausanne, Switzerland, facing
southwest (heading = 220\textdegree, Supplementary Fig.~6).

\subsection{Photovoltaic module}
For the detection of optical signals, we employed a commercially available
115-W monocrystalline silicon photovoltaic (PV) module, commonly used in
small residential installations. The selected module (Victron SPM041151200)
is formed by 36 series-connected cells, providing a nominal maximum power
output of \qty{115}{\W}, an open-circuit voltage of \qty{23.3}{\V}, and a short-circuit
current of \qty{6.6}{\A} under standard test conditions (AM\,1.5G). The module's
physical dimensions are \qtyproduct{1015 x 668 x 30}{\mm}, corresponding to an
active area of approximately \qty{0.68}{\square\m}. In all experiments, the PV
module was connected to an equivalent load resistor of \qty{280}{\ohm}, formed
by two \qty{560}{\ohm} resistors (Vishay Dale RH-50) connected in parallel.

\subsection{Data acquisition system}
To record the electrical signals generated by the PV module, we developed a
custom data acquisition system. The module was connected to the acquisition
electronics via high-current connectors (AMASS XT-30) that allowed any
transient signal produced by the PV module to propagate simultaneously to
the measurement circuitry and load resistor. A series coupling capacitor
removed the DC component of the PV output (high-pass time constant
$\tau_\mathrm{c} \geq \qty{10}{\s}$, measured from the records; see below), and a
dual Schottky diode (BAS40) clamped the buffer input to the supply rails.
The resulting AC signal was buffered by a unity-gain voltage follower
(Analog Devices ADA4099-1), whose high input impedance prevents the
analog-to-digital converter (ADC) from loading the coupling network.

Signal digitization was performed by a 32-bit ARM microcontroller
(STMicroelectronics STM32F405) featuring an integrated 12-bit ADC,
configured for continuous sampling at 10-\unit{\us} intervals
($f_\mathrm{sampling} = \qty{100}{\kSps}$) over a \qtyrange{0}{3.3}{\V} range (\qty{0.8}{\mV} per
code). This rate would be low for current or electric-field measurements,
but for the optical signal the bandwidth is limited by the PV module, not by
the digitizer (see Acquisition bandwidth). In darkness the ADC reads about \qty{52}{\mV} (the dark level), and the
buffer output saturates near \qty{3.3}{\V}, a level reached in 23\% of the records.
Event acquisition was initiated using a threshold-based trigger; when a
sample exceeded a fixed voltage threshold, the system recorded for a minimum
of \qty{500}{\ms}, including the \qty{5}{\ms} before the trigger. If the signal remained
above the threshold at the end of this window, recording was automatically
extended in 100-ms increments until the event concluded. After completion,
the waveform data was transferred from the microcontroller memory to a
Raspberry Pi~4 single-board computer for storage. The Raspberry Pi
time-stamped each record from the trigger edge signalled by the
microcontroller, using its GNSS-disciplined system clock. We define
operationally a PV record as the complete set of optical transients captured
within a single triggered recording, from the initial threshold crossing to
the point where the signal falls back below the threshold. A single record
may therefore include one or more return strokes together with any
M-components and slower luminosity. Two temporally close discharges that put
the PV signal above the detection threshold are consequently registered in
the same record.

\subsection{Acquisition bandwidth}
The acquisition chain passes signals from below \qty{0.02}{\Hz} to at least
\qty{2}{\kHz}. The low limit is set by the AC coupling between the module and the
buffer. A coupling time constant $\tau_\mathrm{c}$ makes the baseline dip
below the dark level after each optical pulse, by an amount inversely
proportional to $\tau_\mathrm{c}$. Dips longer than \qty{3}{\ms} followed only 7\%
of 503 isolated pulses, whereas the same records passed through a simulated
coupling network give 80\% for $\tau_\mathrm{c} = \qty{0.1}{\s}$ and 8\% for
$\tau_\mathrm{c} = \qty{10}{\s}$. Hence $\tau_\mathrm{c}$ is \qty{10}{\s} or longer, and a
signal lasting \qty{200}{\ms} is distorted by at most 2\%. The brightest pulses can
be followed by up to about \qty{80}{\ms} during which weak light is not recorded.
Durations read from the PV record are nevertheless lower bounds, because the
faint end of a luminous interval falls below the detection threshold.

The high limit is set by the module, whose junction capacitance and
\qty{280}{\ohm} load form a first-order low-pass filter\cite{pravettoni2021}
with time constant $\tau_\mathrm{PV}$. The output of such a filter cannot
decay faster than $\exp(-t/\tau_\mathrm{PV})$, whatever the light does. The
fastest of the 2771 cleanest optical pulses in the dataset (peaks of at
least \qty{0.2}{\V} in 798 records) decayed with a time constant of \qty{80}{\us}, so
$\tau_\mathrm{PV} \leq \qty{80}{\us}$\ and the \qty{-3}{\dB} bandwidth is at least
\qty{2}{\kHz} ($f_{-3\,\mathrm{dB}} = 1/(2\pi\tau_\mathrm{PV})$). This \qty{80}{\us}\ limit
spans eight sampling intervals, so it is set by the module, not by the
digitizer, which samples every \qty{10}{\us}\ (Nyquist frequency \qty{50}{\kHz}). A faster
digitizer would record the module's response in finer detail without
extending the bandwidth. The \qty{2}{\kHz} figure is a conservative floor, not a
cut-off: a first-order filter rolls off gradually, and at
$\tau_\mathrm{PV} = \qty{80}{\us}$\ it still passes 37\% of the amplitude at \qty{5}{\kHz}
and 20\% at \qty{10}{\kHz}. A light pulse shorter than $\tau_\mathrm{PV}$ is
therefore still recorded, with a reduced peak and a lengthened tail. The
optical pulses reported here last from hundreds of microseconds to tens of
milliseconds and are separated by milliseconds. The module is therefore able
to resolve individual pulses, with timing shifts and pulse broadening
limited to a fraction of a millisecond at most (the tail of a full-scale
pulse falls below the detection threshold within about \qty{0.5}{\ms}). The module
does, however, broaden the fastest rising edges, so the recorded rise times
are not interpreted as properties of the source.

\subsection{Neuromorphic camera}
Traditionally, optical detection of lightning relies on high-speed,
frame-based cameras that record all pixels at fixed, high frame rates. While
effective, these systems are expensive, bulky, power-intensive, and produce
large volumes of data. Recently, neuromorphic (event-based) cameras have
been explored for lightning
observation\cite{mcreynolds2023,chanrion2024,jones2024,li2025}, motivated by
their reduced cost, size, weight, and power consumption, as well as their
asynchronous acquisition paradigm, which substantially lowers data rates.

For this study, experiments were conducted with a Prophesee EVK4 event-based
camera incorporating a Sony IMX636 sensor. The sensor has a resolution of
$1280\times720$ pixels and a pixel size of \qty{4.86}{\um}. It operates
asynchronously, emitting events in response to light changes with
microsecond temporal precision. The camera was equipped with an 8-mm
objective lens (Soyo SFA0820-5M), which provided a horizontal and vertical
field of view of 41.4\textdegree{} and 23.6\textdegree, respectively. The
camera was controlled using a laptop with the Prophesee Metavision software
stack. The PV acquisition system used a GNSS-disciplined clock and served
time over the local network via NTP to the laptop controlling the
neuromorphic camera. Because camera recording was manually started and
stopped between observed flashes, and NTP synchronization on the laptop
refreshed only at intervals of ${\sim}15$\,minutes, the two optical time
series carry an a priori unknown time offset rather than a fixed lag.

This offset was therefore determined independently for each event-camera
recording used in the manuscript. For the flash shown in
Fig.~\ref{fig:return-stroke} (15 July 2024, 17:23 UTC), the offset was
estimated by locating the first prominent peak in the windowed event-rate
time series and the first prominent peak in the PV waveform and taking their
time difference, giving $\delta t = \qty{58.4}{\ms}$ on the clock of the camera
clip, whose first event lies at \qty{7.2}{\ms}; a cross-correlation-based estimate
for the same flash, performed independently as part of the multi-flash
camera--PV comparison with camera time counted from the first event, gave
\qty{51.5}{\ms} (\qtyrange{51.2}{51.5}{\ms} for the five pulses matched between the two
records, taken individually), equivalent to \qty{58.7}{\ms} on the clip clock, so
the two estimates agree to \qty{0.3}{\ms}. For the separate flash analysed in
Fig.~\ref{fig:slow} and ``Slow processes and continuing-current candidates''
(15 July 2024, 17:24 UTC), the event-camera/PV offset was determined by
cross-correlation of the event-rate time series against the PV waveform,
giving \qty{63.7}{\ms}, again counted from the first camera event (\qtyrange{63.2}{63.6}{\ms}
for the five matched pulses individually). In both flashes the same instant
reads later on the camera clock than on the PV clock.

\subsection{ALDIS/BLIDS network}
Lightning data came from the ALDIS/BLIDS lightning location system, a
central-European network of currently 49 ground-based
sensors\cite{schulz2016,poelman2024}. It locates each detected VLF/LF
electromagnetic pulse by combined time-of-arrival and magnetic direction
finding; we call each located detection an LLS event. For every event, the
data set provides a UTC timestamp (sub-microsecond precision), the peak current amplitude and
polarity, a flash identifier grouping related events, a cloud/ground flag,
and the location-accuracy error ellipse. The flag classifies each LLS event as a cloud-to-ground (CG)
return stroke or an intracloud (IC) pulse. Elsewhere, ``pulse'' refers to
optical pulses in the PV waveform.

For each thunderstorm day, ALDIS/BLIDS events within \qty{60}{\km} of the PV
station were matched individually to the PV records. LLS event times were
registered onto the PV clock by the \qty{+5.40}{\ms} inter-system offset (derived
below from six multi-stroke records). PV peaks were detected on the
median-subtracted waveform smoothed by a Gaussian ($\sigma = 1$ sample,
\qty{10}{\us}), with a minimum separation of \qty{1}{\ms} and a prominence threshold of
$\max(4\times\mathrm{MAD_n},\ 3\%$ of the record maximum$)$, $\mathrm{MAD_n}$ being
the median absolute deviation scaled by 1.4826. An LLS event was confirmed when a
PV peak fell within $\pm\qty{1}{\ms}$ of its registered time, a gate
set by the measured timing agreement (median $|$residual$|$ \qty{0.14}{\ms}). A
record with at least one confirmed LLS event counted as a co-detection. Chance
coincidences were measured by repeating the match with the catalogue shifted
by $\pm$\qtyrange{10}{100}{\ms} ($P_0 = 10.3\%$). Capture fractions (the share of LLS events
confirmed) were corrected for them as $(P - P_0)/(1 - P_0)$, the standard correction for false
alarms\cite{macmillan2005}, and confidence intervals were obtained by
bootstrapping over storm days\cite{davison1997}. The half-efficiency fit and
the checks for trigger bias, mains interference and truncation at \qty{60}{\km} are
given in Supplementary Note~4.

Both systems timestamp from GNSS, but each through its own acquisition and
processing chain, which leaves a systematic offset between them:
$5.40 \pm \qty{0.06}{\ms}$ from 36 LLS event--PV peak pairs of the calibration records,
and a median of \qty{+5.49}{\ms} ($\mathrm{MAD_n}$ \qty{0.18}{\ms}; per-storm medians
\qtyrange{5.28}{5.78}{\ms}) over all 1283 confirmed pairs. The stroke selection,
light-duration measure and statistical test behind the comparison of
long-lasting light after positive and negative return strokes (see ``Slow
processes and continuing-current candidates'') are described in
Supplementary Note~6.

\subsection{Lightning Imager on MTG satellite (MTG-LI)}
The Lightning Imager (LI), onboard the geostationary MTG-I1 satellite,
detects lightning (intra-cloud, inter-cloud and cloud-to-ground) optical
signal in a narrow band centred at atomic oxygen line at \qty{777.4}{\nm} with
${\sim}\qty{1}{\ms}$ temporal sampling and approximately \qty{4.5}{\km} spatial resolution
at nadir\cite{holmlund2021}. We used the Level-2 Lightning Groups product
(EUMETSAT EO:EUM:DAT:0782), in which triggered pixels are aggregated into
events and groups with associated time, geolocation, and radiance. The
15 July 2024 flash analysed in ``Slow processes and continuing-current
candidates'' (Fig.~\ref{fig:slow}) falls within the LI's pre-operational
data release, which preceded the declaration of full operational status on
31 October 2024. We therefore treat the corresponding MTG-LI detections as
corroborating evidence rather than as a validated reference.

Group times mark the start of each \qty{1}{\ms} integration frame, so
sub-millisecond agreement is at the resolution limit of the imager. For the
same flash, cross-correlating the radiance-weighted MTG-LI time series
against the PV waveform gave an offset of \qty{+5.55}{\ms}, within \qty{0.02}{\ms} of the
ALDIS/BLIDS offset derived in the same way for the same flash (+5.53). After
a single \qty{+5.47}{\ms} shift onto the PV-module clock, all six discrete
detections (four ALDIS/BLIDS events and two MTG-LI groups) aligned with
their PV-module current peaks to a median residual of \qty{0.11}{\ms} (RMS
\qty{0.13}{\ms}, maximum \qty{0.21}{\ms}).

The Level-2 product reports the cloud-top optical centroid projected onto
the ellipsoid without parallax correction or cloud-height field. At the
field trials latitude this displaces the reported position ${\sim}\qty{12}{\km}$
north of the ground location. Parallax-corrected positions computed per
flash from the cloud-top emission height, following the standard
geostationary correction geometry\cite{vicente2002}, were provided by
OVE-ALDIS and verified against 3496 time-matched ALDIS/BLIDS strokes (median
offset \qty{12.45}{\km} raw, \qty{1.06}{\km} corrected). Also, see Supplementary Note~5.

\providecommand{\url}[1]{\texttt{#1}}
\providecommand{\ncdoi}[1]{}

\section{Acknowledgements}
We thank the ALDIS/BLIDS (Austrian Lightning Detection and Information
System / BLitz Informations DienSt) for sourcing the lightning location
data.

\section{Author contribution statement}
All authors discussed the results and revised the manuscript. R.B. and F.R.
conceived the study. R.B., F.R., H.Ko., D.L. and M.P. developed the
methodology. R.B. built the acquisition system, performed the laboratory and
field experiments, and wrote the manuscript. R.B., H.Ko. and F.R. analysed the
data. F.R. supervised the work.

\section{Competing interests}
The authors declare no competing interests.

\clearpage
\begin{center}{\LARGE\bfseries Supplementary Information}\end{center}
\supplementaryinformation
\renewcommand{\theHfigure}{S\arabic{figure}}
\renewcommand{\theHtable}{S\arabic{table}}
\renewcommand{\theHsubsection}{S\arabic{suppnote}.\arabic{subsection}}

\suppnote{Number of PV modules in operation}\label{sn:modules}

The International Energy Agency Photovoltaic Power Systems Programme (IEA
PVPS) estimated \qty{2246.5}{\GW} of global installed photovoltaic capacity at the
end of 2024\cite{si-masson2025snapshot}. Modules in current production are
rated from about \qty{435}{\Wp} to \qty{550}{\Wp} in typical residential systems, and up
to \qty{700}{\W} for large utility-scale panels\cite{si-haegel2023,si-masson2025trends}.
Dividing the total installed capacity by the rating of a single module, and
conservatively assuming a fleet average of \qty{500}{\W}, yields close to
4.5~billion modules in operation worldwide. This is a lower bound, \qty{500}{\Wp}
modules are a recent product, residential modules ranged from 150 to \qty{400}{\W}
over most of the deployment history\cite{si-haegel2023}.

\suppnote{PV module response to artificial light pulses}\label{sn:led}

\subsection{Setup and irradiance}\label{sn:led-setup}

\begin{figure}[htbp]
  \centering
  \includegraphics[width=\textwidth]{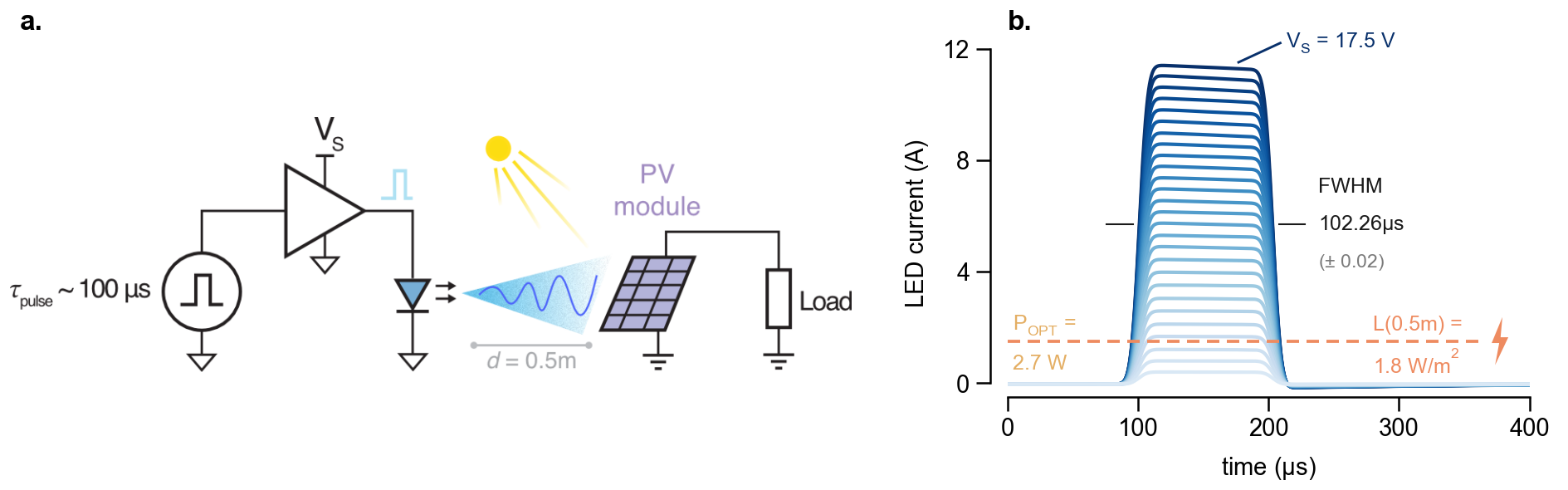}
  \caption{\figtitle{Setup to measure the PV module's response to fast
    optical transients.}
    \panel{a}Test bench: a pulse generator drives a blue (\qty{451}{\nm})
    high-power LED at different voltages $V_\mathrm{S}$. The LED illuminates
    a 115-W monocrystalline-silicon PV module at a distance of
    $d = \qty{0.5}{\m}$.
    \panel{b}LED current $I_\mathrm{LED}$ for the 27 supply levels
    $V_\mathrm{S} = 4.5 \rightarrow \qty{17.5}{\V}$, each trace the average of 10
    acquisitions. The pulse width is constant across the entire sweep at
    FWHM $= 102.26 \pm \qty{0.02}{\us}$, while the peak current spans
    \qtyrange{0.39}{11.39}{\A}, so the luminous intensity is varied independently of the
    pulse shape. The orange dashed line (\symdashed{ncorange}) marks an LED current of
    \qty{1.5}{\A} ($P_\mathrm{OPT} = \qty{2.7}{\W}$), which gives an area-averaged
    irradiance of about \qty{1.8}{\W\per\square\m} over the module aperture at \qty{0.5}{\m}
    (Lambertian emission), of the same order as that of a distant return
    stroke.}
  \label{sfig:led-setup}
\end{figure}

To empirically determine whether a PV module would be able to detect the
luminous signal of a lightning flash, we devised an experimental setup
(Supplementary Fig.~\ref{sfig:led-setup}a) where a high-power LED emitted
short-duration light pulses with irradiance levels comparable to those of
natural flashes.

To emulate light pulses that mimic the intensities and durations typical of
naturally occurring lightning flashes, we utilized a high-power LED (Cree
XLamp XP-G3) as the optical source. When operated in pulsed mode, LEDs of
this class are extremely stable in both emitted intensity and spatial
intensity distribution, making them well suited to reproducible optical
stimuli\cite{si-willert2010}. The device has a typical dominant wavelength
$\lambda_0 = \qty{451}{\nm}$, with a peak-wavelength bin spanning \qtyrange{440}{455}{\nm},
well within the optical emission spectrum of lightning (Fig.~1b). Per watt,
however, crystalline silicon responds only one-third to one-half as
strongly at \qty{451}{\nm} as at \qtyrange{777}{870}{\nm}\cite{si-witherell1970,si-boivin1986}, where
lightning emits much of its light, so per W/m$^{2}$ the LED produces less
photocurrent than lightning does and the test is conservative. The
manufacturer specifies a minimum radiant flux of \qty{730}{\mW} at \qty{350}{\mA}, and
capable of producing a radiant flux of $\phi_\mathrm{r} = \qty{3.4}{\W}$ at the
maximum rated forward current $I_\mathrm{f,max} = \qty{2}{\A}$. We positioned the
LED on the module axis at $d_\mathrm{LED\text{--}PV} = \qty{0.50}{\m}$. At this
distance the module (\qtyproduct{1015 x 668}{\mm}, \qty{0.68}{\square\m} active area)
intercepts 45\% of the LED's radiant flux, giving an area-averaged
irradiance at the module of $E_\mathrm{LED} = \qty{2.2}{\W\per\square\m}$ at \qty{2}{\A}. For
comparison, Quick and Krider\cite{si-quick2013} measured the optical radiation
of cloud-to-ground strokes at \qtyrange{5}{32}{\km} using a silicon photodiode with a
flat spectral response between 400 and \qty{1000}{\nm}, essentially the response
band of a silicon PV module, and reported median peak optical powers
$P_\mathrm{o} = 4.4\times10^{9}$\,W for subsequent strokes re-illuminating
an existing channel and $1.8\times10^{10}$\,W for negative first strokes.
Inverting the isotropic point-source relation by which those powers were
obtained from the measured irradiance, $P_\mathrm{o} = 4\pi R^{2} L_P$,
gives $E_\mathrm{RS} = 3.5$ and \qty{14.3}{\W\per\square\m} respectively at
$R = \qty{10}{\km}$ for negative first strokes\cite{si-quick2013}. The peak optical
power reported by Guo and Krider\cite{si-guo1982} for negative cloud-to-ground
strokes in Florida extends this range down to \qty{1.8}{\W\per\square\m}. The irradiance
delivered by our LED is therefore of the same order as that of a distant
return stroke, and lies within the factor of 2 uncertainty that Quick and
Krider\cite{si-quick2013} attribute to the isotropic approximation at ranges of
about \qty{10}{\km} and below.

To generate light pulses with durations similar to natural lightning return
strokes, of order \qty{100}{\us}, we devised an LED driving circuit capable of
generating fast current pulses of up to \qty{12}{\A}. An external control signal,
generated by a microcontroller, triggered a MOSFET transistor to discharge a
capacitor bank through the LED. A low-inductance \qty{2}{\ohm} resistor
(Caddock MP2060), connected in series with the LED, allowed adjusting the
current level by varying the supply voltage $V_\mathrm{S}$ via a
computer-controlled power supply (Rigol DP832A). Despite the LED maximum
constant current of $I_\mathrm{f,max} = \qty{2}{\A}$, the injection of
short-duration, low-duty cycle (1\%) current pulses permitted exceeding the
specified limit without causing damage to the LED. This approach allowed us
to achieve high radiant flux levels. We illuminated the 115-W PV module (see
Methods) with light pulses of $\tau_\mathrm{p} = 102.26 \pm \qty{0.02}{\us}$\ (mean
full width at half maximum $\pm$ s.d.) and varied the luminous signal
intensity across 27 levels by adjusting the circuit's supply voltage
$V_\mathrm{S}$ from 4.5 to \qty{17.5}{\V} (Supplementary Fig.~\ref{sfig:led-setup}b).

Electrical parameters of the experiment (e.g., $I_\mathrm{f}$,
$V_\mathrm{S}$, $V_\mathrm{PV}$, $V_\mathrm{pulse}$) were sampled at \qty{10}{\MHz}
during \qty{1}{\ms} using a digital oscilloscope (Rigol MSO5204). The setup was
installed indoors under uncontrolled illumination (ceiling lights on and
daylight entering the windows), with illuminance values of \qtyrange{48}{50}{\lux}. As
discussed below, this background light, together with the non-uniform
illumination of a \qty{0.68}{\square\m} series string by a point source at \qty{0.5}{\m},
places the module in a different operating regime from the dark, uniformly
illuminated conditions of the field campaign.

\subsection{Amplitude response}\label{sn:led-amplitude}

\begin{figure}[htbp]
  \centering
  \includegraphics[width=120mm]{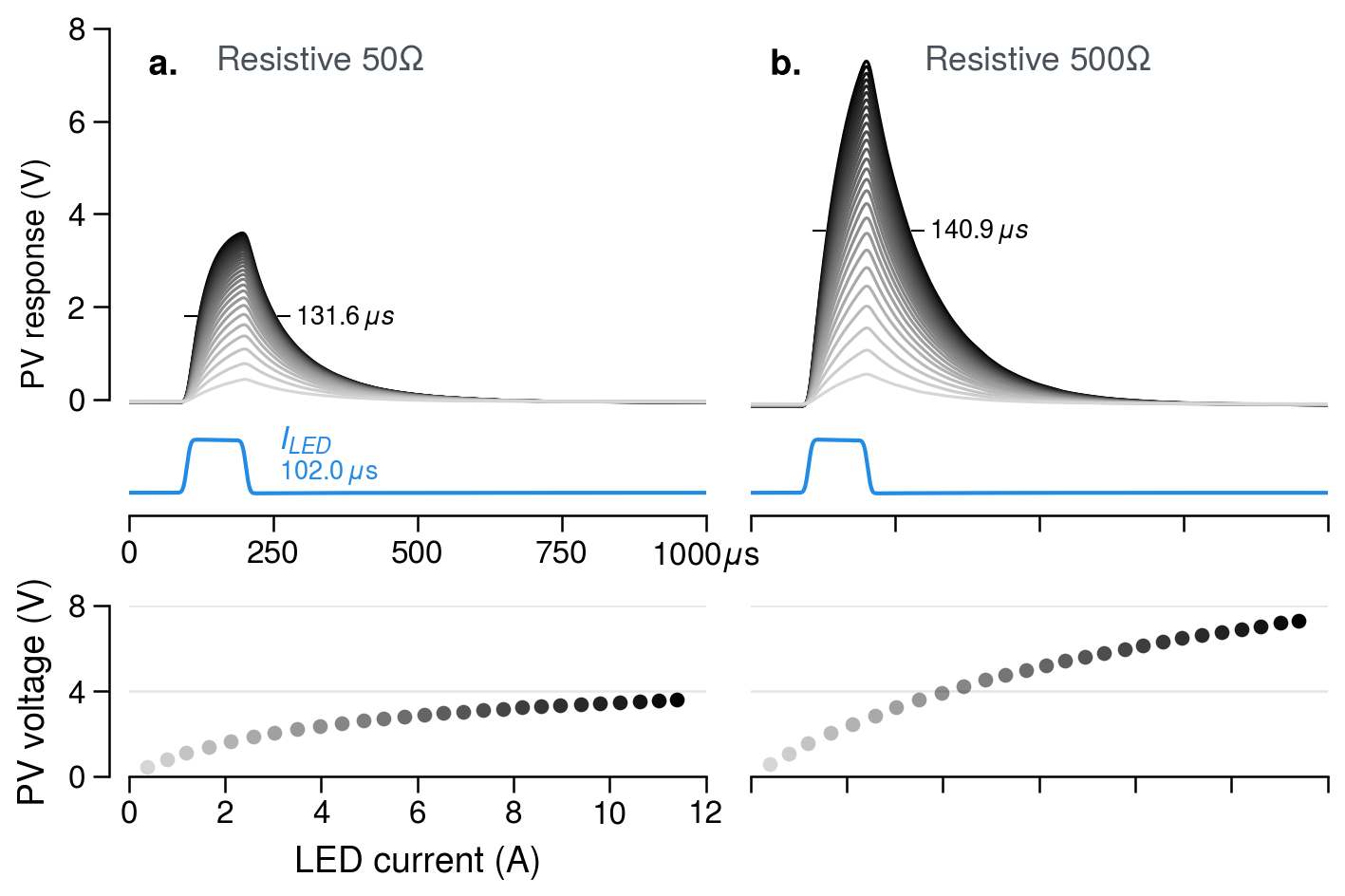}
  \caption{\figtitle{Response of a solar PV module to pulses of light
    emulating lightning flashes.}
    (Top) PV module response to fast optical pulses,
    $\tau_\mathrm{p} \sim \qty{100}{\us}$, from a source at \qty{0.5}{\m}, when connected
    to resistive loads of \qty{50}{\ohm} (a) and \qty{500}{\ohm} (b). Gray
    curves~\symline{curvegrey}: $V_\mathrm{PV}$ at the 27 levels of luminous intensity. The blue
    curve (\symline{ledblue}): current through the LED, in arbitrary units, as a temporal
    reference for when light was impinging on the module. (Bottom) Peak
    module response versus LED current.}
  \label{sfig:led-response}
\end{figure}

Supplementary Fig.~\ref{sfig:led-response} shows the module voltage
$V_\mathrm{PV}$ when connected to resistive loads with values of
\qty{50}{\ohm} (Supplementary Fig.~\ref{sfig:led-response}a) and
\qty{500}{\ohm} (Supplementary Fig.~\ref{sfig:led-response}b). In both
configurations, the fast LED light stimulus (blue curve~\symline{ledblue}) elicited a clear
response, from \qty{0.47}{\V} at the lowest drive to \qty{3.7}{\V} (\qty{50}{\ohm}) and
\qty{7.4}{\V} (\qty{500}{\ohm}) at the highest, confirming that a 115-W module
produces sufficient photoelectrons to generate a measurable signal at
irradiances comparable to those of distant return strokes (black curves~\symline{black}).

The peak response grows more slowly than the LED current (Supplementary
Fig.~\ref{sfig:led-response}, bottom): a 29-fold increase in drive, from
0.39 to \qty{11.39}{\A}, raises $V_\mathrm{PV}$ only 8-fold with \qty{50}{\ohm} (0.47
to \qty{3.7}{\V}) and 12-fold with \qty{500}{\ohm} (0.64 to \qty{7.4}{\V}), and the
\qty{50}{\ohm} data are well described by
$\Delta V = 1.4\,\mathrm{V}\cdot\ln(1 + I_\mathrm{LED}/0.9\,\mathrm{A})$.
Such compression is characteristic of cells operating on the diode part of
their $I$--$V$ curve. On the bench this is expected: a point source at
\qty{0.5}{\m} illuminates a \qtyproduct{1.0 x 0.67}{\m} string of 36 series-connected cells
unevenly, so the excess photocurrent of the best-lit cells cannot flow
through the least-lit ones and forward-biases the best-lit cells' own
junctions, and the background light adds a standing photocurrent. The bench
response is therefore governed by the cells' diode behaviour rather than by
the external load.

\subsection{Temporal response and the field configuration}\label{sn:led-temporal}

The temporal response reflects the same diode-dominated regime. The
module-voltage pulse is broader than the LED-current pulse (FWHM \qty{132}{\us}\
with \qty{50}{\ohm} and \qty{141}{\us}\ with \qty{500}{\ohm}, against \qty{102.3}{\us}), and
its leading edge rises (10--90\%) in \qtyrange{56}{76}{\us}, against \qty{12.9}{\us}\ for the
current. Single-pole fits give time constants of \qtyrange{85}{108}{\us}\ that do not
change when the load is increased ten-fold, so the response is set by the
cells' diode behaviour under uneven illumination, not by the product of the
module capacitance and the load.

These bench conditions differ from the deployed configuration: in the field
the module is illuminated nearly uniformly by the distant flash and cloud
above it, operates in darkness across a \qty{280}{\ohm} load, and is not
subject to the cell-to-cell mismatch that dominates on the bench. In that
regime its response is governed by the junction capacitance, is linear in
photocurrent to first order, and is at least as fast. The bench test
therefore establishes detection and the magnitude of the response, but not
the time response of the field instrument, which is bounded directly from
the lightning records in Methods ($\tau_\mathrm{PV} \leq \qty{80}{\us}$).

\suppnote{A second flash recorded by the event camera and the PV module}\label{sn:second-flash}

\begin{figure}[H]
  \centering
  \includegraphics[width=120mm]{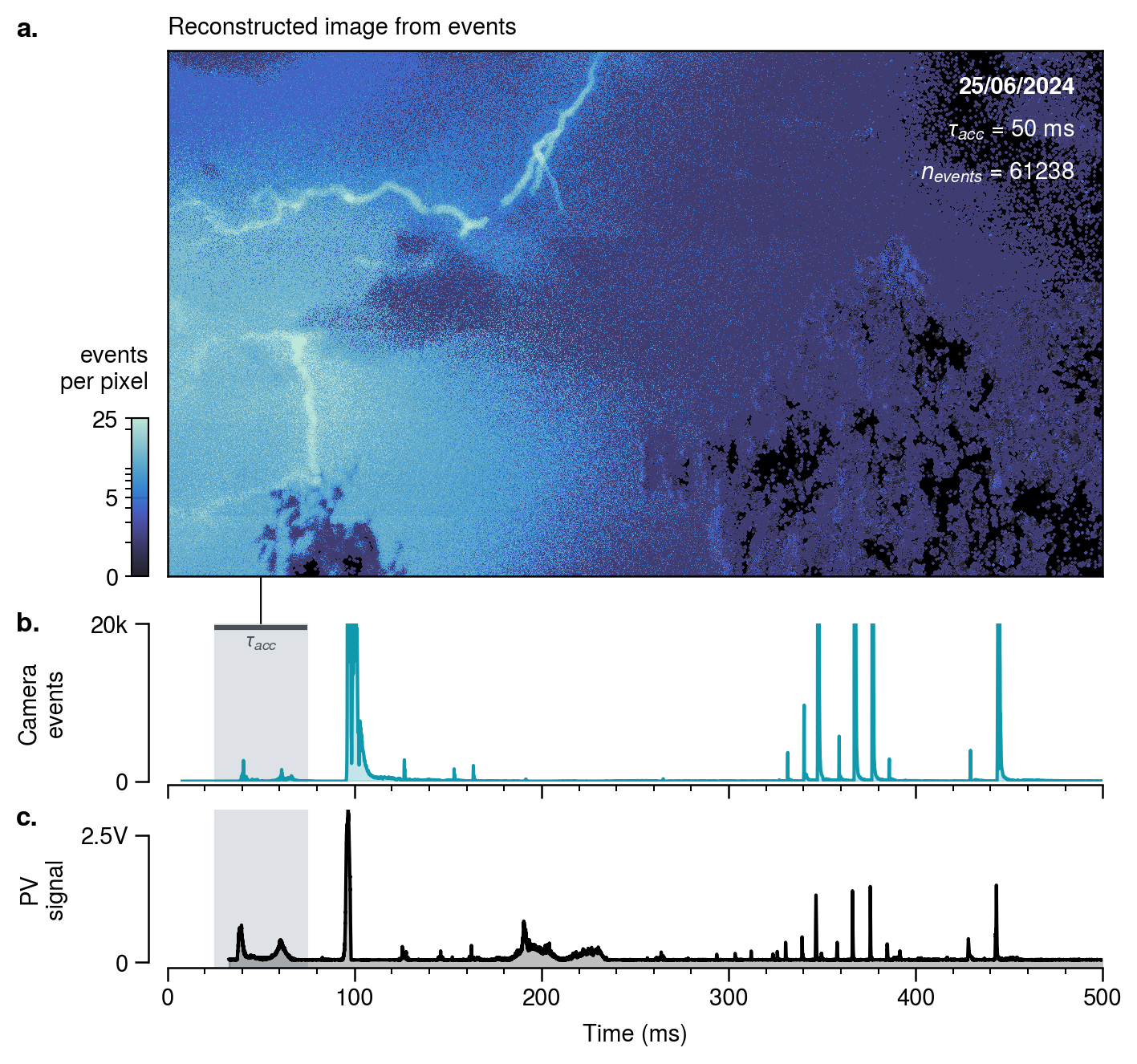}
  \caption{\figtitle{A solar PV module captures the optical and electrical
    signature of a lightning flash, recorded on 25/06/2024 at
    ${\approx}$19:24:48 (local time).}
    \panel{a}Event-camera image of the flash, reconstructed as a 2D
    event-count map of optical events per pixel over an accumulation period
    $\tau_\mathrm{acc} = \qty{50}{\ms}$, with logarithmic normalization (colour
    bar).
    \panel{b}Optical event rate (\qty{100}{\us} bins); the grey band marks
    the $\tau_\mathrm{acc}$ window of (a) and the first peak is the first
    return stroke.
    \panel{c}Corresponding PV-module signal, time-aligned to (b) on the
    first return-stroke peak ($t = \qty{33.0}{\ms}$). No coincident ALDIS/BLIDS
    lightning-location data were available for this flash. Supplementary
    Movie~3.}
  \label{sfig:second-flash}
\end{figure}

\suppnote{Capture of ALDIS/BLIDS events by the PV module}\label{sn:capture}

\subsection{Matching and chance correction}\label{sn:matching}

Among the 1584 ALDIS/BLIDS events located within \qty{60}{\km} of the PV module and
falling inside a PV record, 1283 (81.0\%) coincided with a PV
optical peak within $\pm\qty{1}{\ms}$. Chance coincidences were estimated by
repeating the match after shifting the catalogue of ALDIS/BLIDS events by
$\pm$\qtyrange{10}{100}{\ms}, sufficient to remove genuine associations but short
compared with the records, so that most displaced events still fall inside
one (events displaced outside every record were not counted). In these
displaced runs, 10.3\% of events fell within $\pm\qty{1}{\ms}$ of a peak, close to
8.7\% expected from the mean within-record peak rate ($2\tau\lambda$;
$\tau = \qty{1}{\ms}$, $\lambda = 43.7$ peaks/s), and slightly higher because PV
peaks cluster within flashes. This chance probability $P_0$ was determined
separately for every subset quoted (Supplementary Table~\ref{stab:capture};
e.g. 7.1\% for CG return strokes and 12.4\% for IC pulses). Because it
applies only to events without a genuine counterpart, the chance-corrected
capture fraction, $(P - P_0)/(1 - P_0)$, was 78.8\% (95\% CI 73.8--84.3\%.
Bootstrap over storm days, since atmospheric discharges within a storm are
not independent), with approximately 35 of the 1283 matches (2.7\%)
expected to be spurious. The half-efficiency range was obtained from a
maximum-likelihood fit\cite{si-finney1971} of
$P = P_0 + (1 - P_0)\cdot\mathrm{logistic}(a + b\log_{10} d)$, with $d$
the distance from the module.

\begin{table}[htbp]
  \caption{\textbf{PV capture of ALDIS/BLIDS events (``Detection of return
    strokes and cloud pulses'' in the main text).} Raw coincidences, chance
    levels and chance-corrected capture fractions for events falling inside
    a PV record.}
  \label{stab:capture}
  \centering\footnotesize\setlength{\tabcolsep}{5pt}
  \begin{tabular}{@{}lllll@{}}
    \hline
    Events & Tested & Coincident & Chance level $P_0$ & Captured \\
           & (of located) &   &   & \\
    \hline
    All, $\leq \qty{60}{\km}$   & 1584 of 45,109 & 1283 (81.0\%) & 10.3\% & 78.8\% (73.8--84.3\%) \\
    CG return strokes    & 654  & 604 (92.4\%) & 7.1\%  & 91.8\% (87.8--94.3\%) \\
    CG at $\leq \qty{25}{\km}$  & 596  & 568 (95.3\%) & 6.9\%  & 95.0\% (92.7--96.4\%) \\
    CG at \qtyrange{25}{30}{\km}     & 25   & 20 (80.0\%)  & 9.8\%  & 78\% ($n = 25$) \\
    CG at \qtyrange{30}{40}{\km}     & 17   & 11 (64.7\%)  & 10.1\% & 61\% ($n = 17$) \\
    IC pulses            & 930  & 679 (73.0\%) & 12.4\% & 69.2\% (63.7--75.3\%) \\
    All, \qtyrange{60}{200}{\km}     & 1929 & 203 (10.5\%) & 10.5\% & 0.1\%; capture \\
                         &      &              &        & fraction $< 4.1$\% \\
    \hline
  \end{tabular}
\end{table}

\subsection{Discharge type and distance}\label{sn:type-distance}

Capture differed markedly by discharge type: 604 of 654 LLS-classified
cloud-to-ground (CG) strokes were captured (92.4\%), compared with 679 of
930 intracloud (IC) pulses (73.0\%). The chance-coincidence probability was
also higher for IC pulses than for CG strokes (12.4\% versus 7.1\%),
reflecting their occurrence during more optically active intervals.
Correcting each class for its own chance level gives capture fractions of
91.8\% (CG) and 69.2\% (IC), which widens the separation from 19 to 23
percentage points. This is consistent with the brighter, more impulsive
optical emission of return strokes, compared with in-cloud discharges, whose
light is generally weaker and broadened by scattering in the cloud.

\begin{figure}[htbp]
  \centering
  \includegraphics[width=120mm]{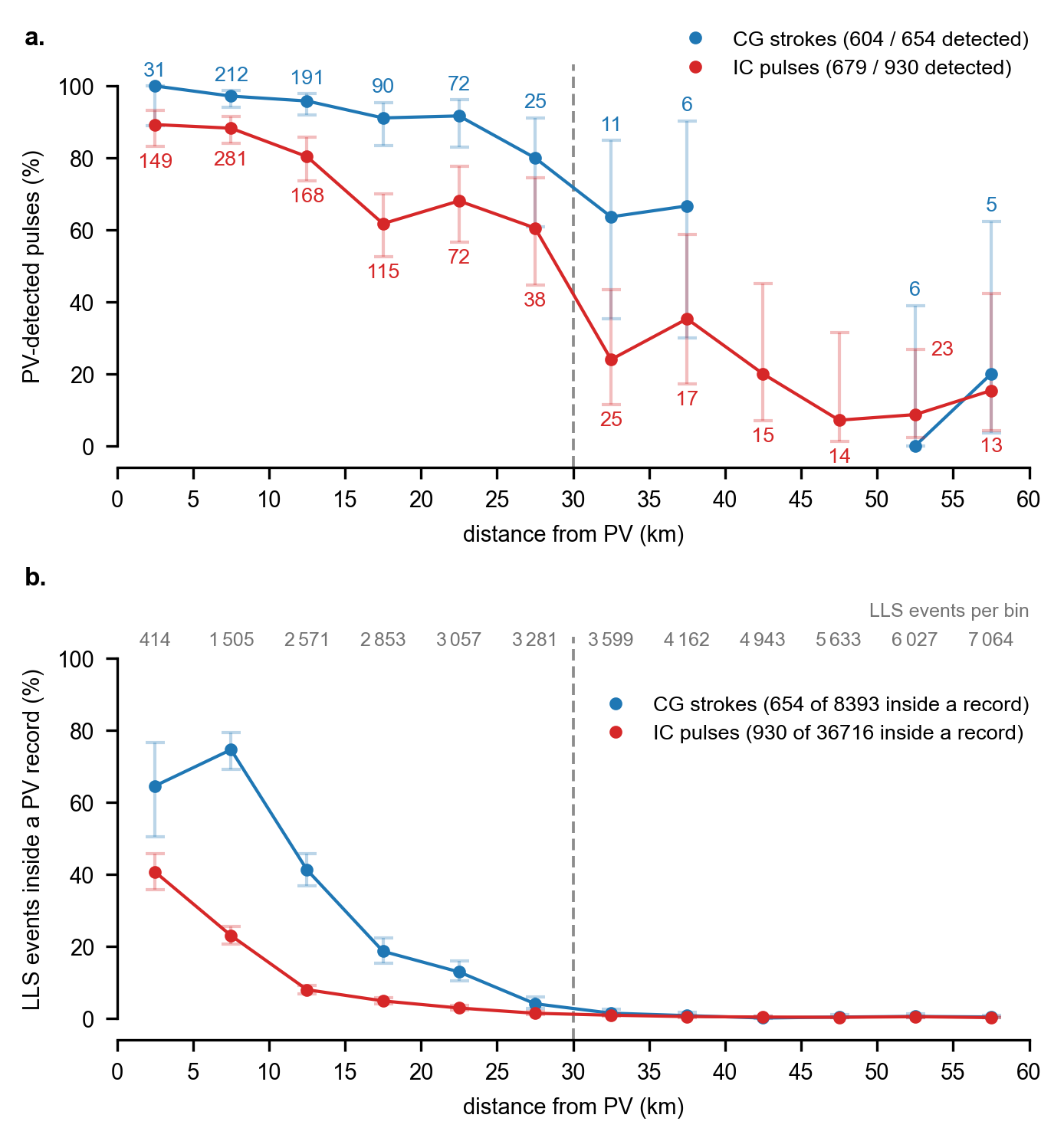}
  \caption{\figtitle{Distance dependence of PV detection of ALDIS/BLIDS
    events.}
    \panel{a}Fraction of ALDIS/BLIDS events, occurring inside a PV record,
    that coincided with a PV optical peak within $\pm\qty{1}{\ms}$ (after the
    \qty{5.40}{\ms} inter-system correction), in \qty{5}{\km} bins, for cloud-to-ground
    (CG) strokes (blue~\symlinedot{mplblue}) and intracloud (IC) pulses (red~\symlinedot{mplred}). Markers are raw
    fractions, not corrected for chance. Numbers give the tested events in
    each bin, error bars are Wilson 95\% intervals, and the dashed line~\symdashed{refgrey} marks
    \qty{30}{\km}. Two CG bins with fewer than 5 strokes (\qtyrange{40}{50}{\km}; 4 of 5
    detected) are omitted, which breaks the CG line. Overall, 1283 of 1584
    events (81.0\%) were detected by the PV module, over all 20 storm days.
    \panel{b}Share of all ALDIS/BLIDS events within \qty{60}{\km} that fell inside
    a PV record and could therefore be tested in (a). Same bins and colors.
    Error bars are Wilson 95\% intervals, and grey numbers give the LLS
    events per bin (CG + IC). In total, 1584 of 45,109 events fell inside a
    record.}
  \label{sfig:distance}
\end{figure}

CG capture remained at 90--100\% up to approximately \qty{25}{\km}, whereas IC
capture was lower at all distances and began to fall at shorter range,
beyond approximately \qtyrange{10}{15}{\km} (Supplementary Fig.~\ref{sfig:distance}a).
Beyond \qty{25}{\km}, chance-corrected CG capture fell to 78\% at \qtyrange{25}{30}{\km} and
61\% at \qtyrange{30}{40}{\km} (Supplementary Table~\ref{stab:capture}). For CG strokes
and IC pulses combined, the fit described in Supplementary
Note~\ref{sn:matching} places the half-efficiency range at \qty{26}{\km}
(\qtyrange{23}{32}{\km}). These values are conditional capture fractions for
ALDIS/BLIDS events falling inside a PV record.
They are not the absolute detection efficiency of the instrument.
Nevertheless, the decline beyond approximately \qtyrange{25}{30}{\km} gives an empirical
measure of the module's effective optical range under the sampled
conditions.

\subsection{Capture behind module plane}\label{sn:orientation}

\begin{figure}[htbp]
  \centering
  \includegraphics[width=\textwidth]{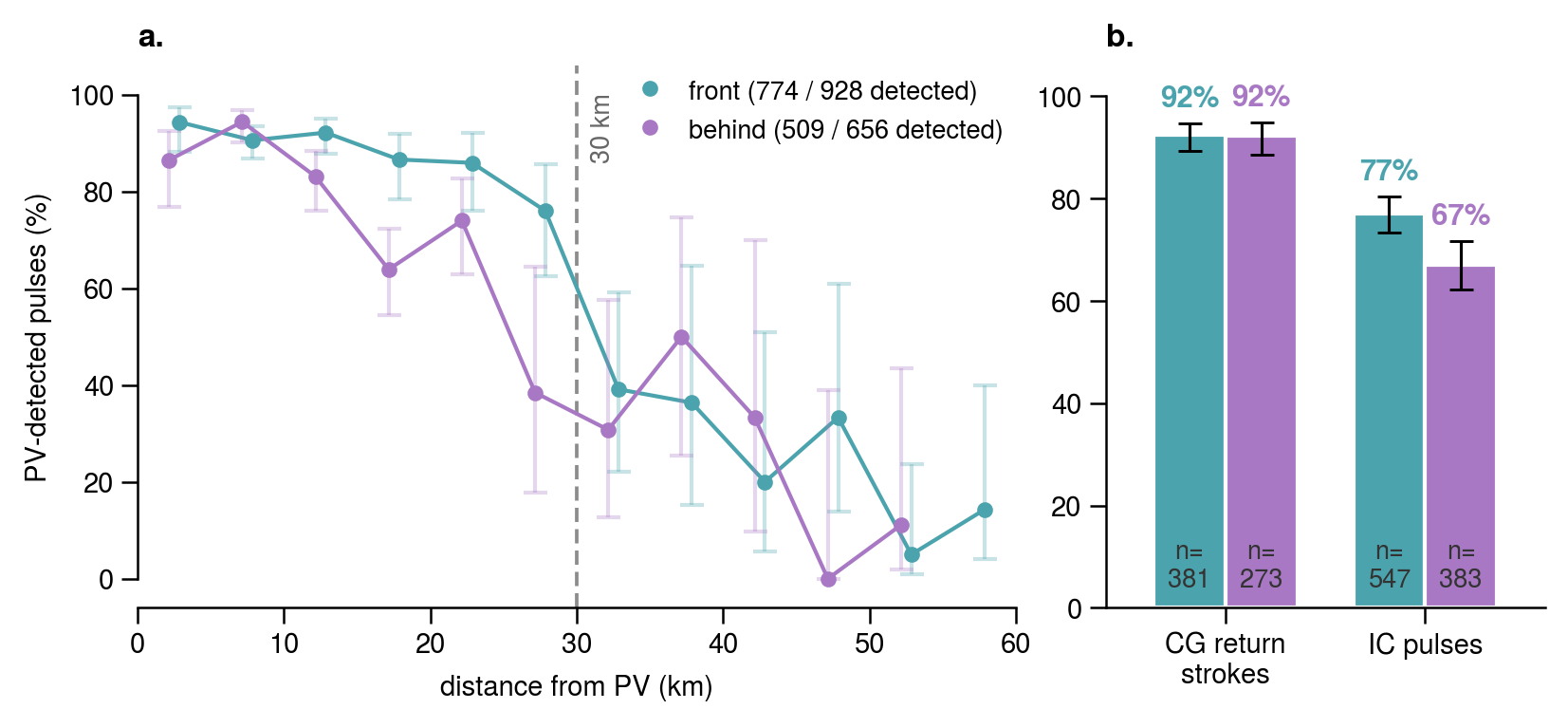}
  \caption{\figtitle{Orientation independence in PV capture of
    ALDIS/BLIDS-located events ($\leq \qty{60}{\km}$, all 20 storm days).}
    \panel{a}Capture fraction vs.\ distance from the PV module in \qty{5}{\km}
    bins, front~\symlinedot{fronteal} vs.\ behind~\symlinedot{behindpurple} the panel plane, with CG strokes and IC pulses
    pooled. The lower behind-plane values at \qtyrange{15}{30}{\km} come from IC pulses.
    Bins with fewer than 5 events are omitted, and the dashed line~\symdashed{refgrey} marks
    \qty{30}{\km}.
    \panel{b}Capture fraction by discharge type (CG return strokes vs.\ IC
    pulses), front vs.\ behind; $n$ gives the events in each group.
    Fractions are raw, not corrected for chance. Error bars are Wilson 95\%
    intervals.}
  \label{sfig:orientation}
\end{figure}

Of the 1283 captured pulses, 509 lay behind the module's plane (more than
90\textdegree{} in azimuth from its 220\textdegree{} heading). They were
timed as precisely as those in front (median $|$residual$|$ \qty{0.14}{\ms} on both
sides). Within \qty{60}{\km}, CG return strokes were captured equally often from
either side (92\% vs 92\%, within about 2 percentage points in every \qty{5}{\km}
bin to \qty{25}{\km}; Supplementary Fig.~\ref{sfig:orientation}). IC pulses were
captured less often from behind (67\% vs 77\%; Mantel--Haenszel odds ratio
1.7 within storms and \qty{5}{\km} bins, $p = 0.03$). Chance levels do not differ
by side, so both results hold after chance correction. At equal distance,
signals from behind were 40\% weaker (factor 0.60, 95\% CI 0.45--0.79). That
is a conservative estimate, because of threshold truncation and saturation.
The module thus needs no direct line of sight: scattered light from behind
its plane is weaker, but return strokes are detected as reliably as from the
front.

\subsection{Bias checks}\label{sn:bias}

The capture fractions in Supplementary Notes~\ref{sn:matching}--\ref{sn:orientation}
could be biased by three features of the analysis: records are opened by the
PV signal itself, records affected by \qty{50}{\Hz} mains ripple are retained, and
the ALDIS/BLIDS catalogue is limited to \qty{60}{\km}. First, because recording is
triggered by the PV signal, a pulse that opened a record is captured almost
by construction (532 of the 547 pulses within $\pm\qty{1}{\ms}$ of a trigger).
Among the 796 pulses arriving \qtyrange{20}{495}{\ms} after the trigger, a window
covered by every record so that record length cannot select pulses, the
capture fraction is 75.9\% (72.1--80.4\%), against 78.7\% (75.7--82.0\%) for
all pulses (both chance-corrected and standardised to the type $\times$
distance mix of the full set), so triggering inflates capture by only about
3 percentage points. Second, the 275 of 1073 records with mains ripple,
identified by folding each record at the \qty{20}{\ms} mains period and comparing
with control periods, gave the same chance-corrected capture as the
remainder (79.3\% vs 78.7\%) and a lower chance floor (7.2\% vs 11.1\%), so
mains interference neither creates nor hides coincidences. As a precaution,
these records, plus 17 more flagged by the processing pipeline (292 in
total), were excluded from the comparison of long-lasting light after
positive and negative return strokes (``Slow processes and
continuing-current candidates'' in the main text). Third, in a dedicated
ALDIS/BLIDS extract to \qty{200}{\km}, the 1929 LLS events located \qtyrange{60}{200}{\km} away
that fell inside a record were captured at 10.5\%, equal to their own chance
floor, so the \qty{60}{\km} radius excludes no measurable capture.

\suppnote{Four-instrument registration of the Fig.~5 flash}\label{sn:registration}

The flash analysed in Fig.~5 was detected independently by the photovoltaic
(PV) module, the event camera, the ALDIS/BLIDS lightning-location system,
and the MTG Lightning Imager (LI). The two LI detections were confirmed
against the primary EUMETSAT product (LI Lightning Groups,
EO:EUM:\allowbreak DAT:\allowbreak 0782): two optical groups, M1 (3 events, radiance
\qty[per-mode=power]{9.0}{\mW\per\square\m\per\steradian}, 17:24:06.797 UTC) and M2 (2 events,
\qty[per-mode=power]{10.5}{\mW\per\square\m\per\steradian}, 17:24:07.004 UTC), both assigned by the
product to LI flash 20471873. Independent of any inter-system clock offset,
group M1 falls \qtyrange{0.13}{0.32}{\ms} from ALDIS/BLIDS events E3 (\qty{-15.0}{\kA}) and
E4 (\qty{+7.3}{\kA}); M2 has no contemporaneous ALDIS/BLIDS event. Registered onto
the PV-module clock using the \qty{+5.47}{\ms} shift derived in Methods, all six
discrete detections (four ALDIS/BLIDS events, two MTG-LI groups) fall on
PV-signal peaks\pvfigfive{} (M1 at \qty{188}{\ms}, M2 at \qty{395}{\ms}) with a median residual of
\qty{0.11}{\ms} (RMS \qty{0.13}{\ms}, maximum \qty{0.21}{\ms}). The same flash is thus registered
to sub-millisecond accuracy by four instruments based on different methods
(VLF/LF sferics, ground-based broadband optical photometry, narrowband
optical satellite imaging).

Spatially, the raw LI group positions lie ${\sim}\qty{22}{\km}$ north of the
ALDIS/BLIDS strokes, as expected for cloud-top optical centroids viewed
obliquely from geostationary orbit. The parallax correction supplied with
the dataset (per-flash emission height, \qty{8.69}{\km} for this flash; see
Methods) places them within \qtyrange{1.7}{1.9}{\km} of the PV station and
\qtyrange{8.9}{11.2}{\km} north of the strokes. The correction was validated against
ground truth: pairing LI groups with ALDIS/BLIDS strokes recorded on 15 July
2024 on time alone ($\pm\qty{3}{\ms}$, with no spatial criterion) yields 3496
co-detections, whose raw LI positions lie a median \qty{12.45}{\km} north of the
ground strokes and whose parallax-corrected positions lie a median \qty{1.06}{\km}
north. The residual of the Fig.~5 flash is not a height artifact, removing
it would require an emission height of \qtyrange{15.2}{16.7}{\km}, far above the
\qty{9.6}{\km} cloud-top maximum measured by MSG/SEVIRI over this storm. It is
consistent with a horizontal separation between the elevated cloud-top
optical source and the channel-to-ground attachment, which ALDIS/BLIDS
locates to \qtyrange{0.19}{0.32}{\km}. Such separations are the norm rather than the
exception: within the same 3496 pairs, the median corrected-LI-to-stroke
separation is \qty{6.3}{\km}, comparable to the MTG-LI pixel size of about \qty{7}{\km}
over central Europe\cite{si-eumetsat2026}, and 30\% exceed \qty{8}{\km}, placing this
flash near the 90th percentile. Together with the sub-millisecond temporal
registration above, this establishes that all four instruments recorded the
same flash.

\begin{figure}[htbp]
  \centering
  \includegraphics[width=\textwidth]{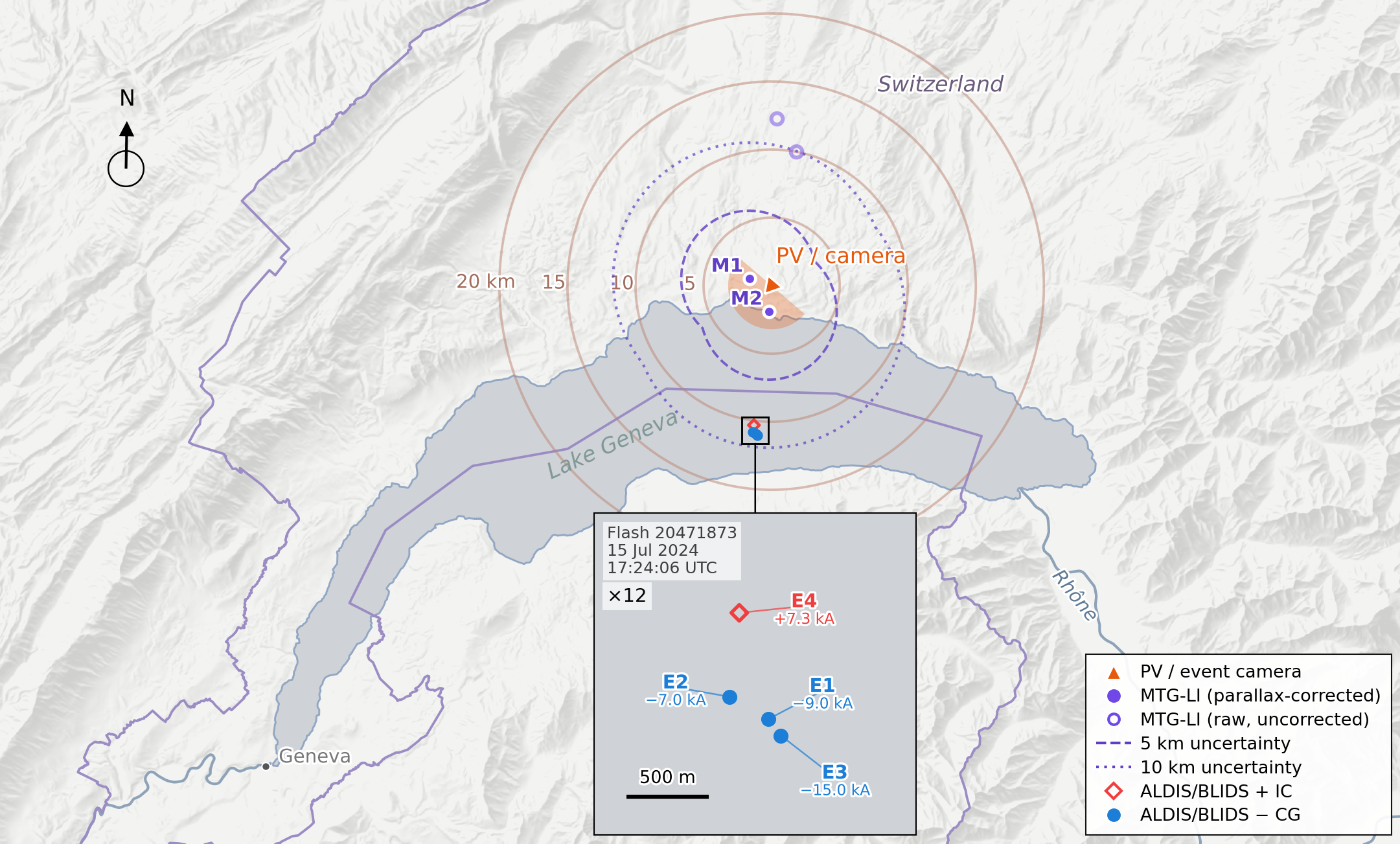}
  \caption{\figtitle{Multi-instrument geolocation of the Fig.~5 flash
    (20471873, 15 July 2024, 17:24:06 UTC).}
    Plan view over the Lake Geneva region. The orange triangle (\symtri{ncorange}) is the
    co-located PV-module / event-camera station near Lausanne (azimuth
    220\textdegree); brown rings~\symcirc{ringbrown} give range from the station at \qty{5}{\km} steps.
    ALDIS/BLIDS strokes lie ${\sim}\qty{11}{\km}$ south, over the lake, and are
    magnified $\times12$ in the framed inset. MTG-LI optical groups are shown
    both as delivered, raw cloud-top positions (open violet~\symcirc{ncviolet}, ${\sim}\qty{22}{\km}$
    north), and after parallax correction at this flash's emission height of
    \qty{8.69}{\km} (filled violet~\symdot{ncviolet}). Dashed~\symdashed{mtgviolet} and dotted~\symdotted{mtgviolet} contours are the
    merged \qty{5}{\km} and \qty{10}{\km} post-correction geolocation-uncertainty halos.
    Background: continuous-tone neural shaded relief
    (U-Net\cite{si-farmakis2024}) from Copernicus DEM GLO-30; lake outline and
    the Swiss--Franco border from Swisstopo.}
  \label{sfig:map}
\end{figure}

\suppnote{Long-lasting light after positive return strokes}\label{sn:long-light}

\subsection{Stroke selection, light duration and test}\label{sn:long-light-test}

The comparison of long-lasting light after positive and negative return
strokes in ``Slow processes and continuing-current candidates'' (main text)
used strokes within \qty{20}{\km} in records extending $\geq \qty{100}{\ms}$ beyond the
stroke, excluding the 292 records flagged for mains ripple (Supplementary
Note~\ref{sn:capture}), strokes arriving when the record had already been
lit for $\geq \qty{5}{\ms}$, and strokes that saturated the PV signal; the
remaining 24 positive and 203 negative strokes have similar median PV peaks
(877 and \qty{897}{\mV}). The light duration is the time until the smoothed
envelope (\qty{2.5}{\ms} running median above the dark level) falls below \qty{5}{\mV},
merging gaps shorter than \qty{5}{\ms}. Light lasting $\geq \qty{12}{\ms}$ followed 5
positive and 3 negative strokes (two-sided Fisher's exact test; significant
for any threshold of \qtyrange{8}{15}{\ms}, $p \leq 1.3\times10^{-3}$). In-cloud flashes
(no located return stroke), represented by their first IC pulse, were
treated in the same way (55 of 207 with $\geq \qty{12}{\ms}$ of light).

\subsection{Examples}\label{sn:long-light-examples}

\begin{figure}[htbp]
  \centering
  \includegraphics[width=120mm]{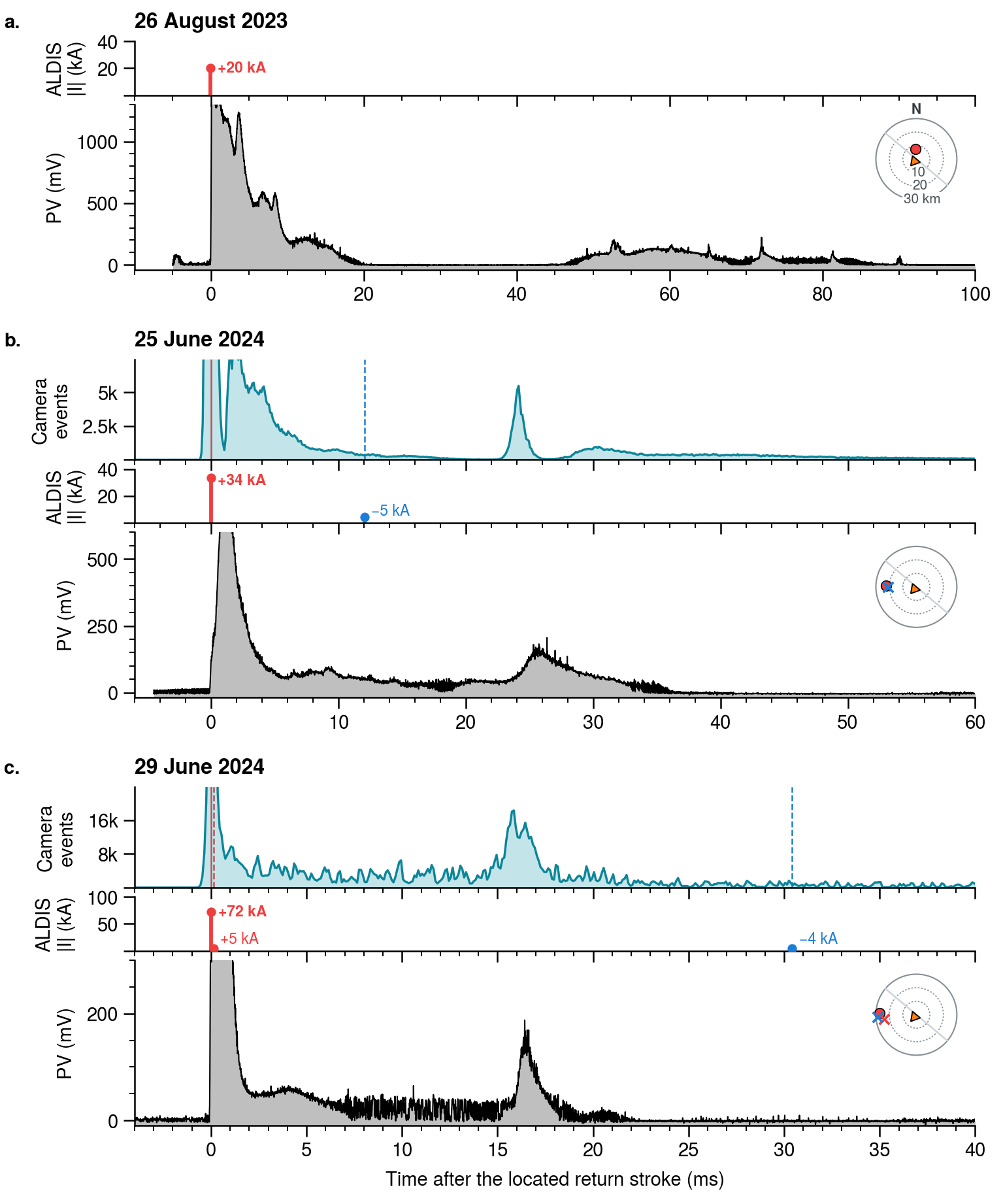}
  \caption{\figtitle{Continuing-current candidates after positive return
    strokes.}
    \panel{a}26 August 2023, 10:36:06 UTC, \qty{+20}{\kA} at \qty{7.4}{\km};
    \panel{b}25 June 2024, 17:09:43 UTC, \qty{+34}{\kA} at \qty{22.5}{\km};
    \panel{c}29 June 2024, 20:31:20 UTC, \qty{+72}{\kA} at \qty{27.3}{\km}. Only (a) lies
    within the \qty{20}{\km} sample of the test in Supplementary
    Note~\ref{sn:long-light-test}. Time is measured from the located positive
    stroke. Bottom: PV signal (grey, raw), axis capped (stroke peaks 2.1,
    0.8 and \qty{1.2}{\V}). Middle: ALDIS/BLIDS events (bar height, peak current;
    solid~\symline{black}, CG return strokes; dashed~\symdashed{black}, in-cloud
    pulses; red~\symdot{ccred}, positive; blue~\symdot{ccblue}, negative). Top (b, c): event-camera events per \qty{100}{\us}.}
  \label{sfig:cc-positive}
\end{figure}

Supplementary Fig.~\ref{sfig:cc-positive} shows three flashes in which the
PV signal stays elevated for \qtyrange{20}{36}{\ms} after a positive return stroke, with
M-component-like pulses (Supplementary Fig.~\ref{sfig:cc-positive}a,c) or a
re-brightening (Supplementary Fig.~\ref{sfig:cc-positive}b) superimposed.
The durations are lower bounds, because the faint end of the light falls
below the detection threshold (Methods). Where it was recording
(Supplementary Fig.~\ref{sfig:cc-positive}b,c), the event camera registered
the later pulses within \qty{1}{\ms} of the PV module, although both strokes lie
outside its field of view. As discussed in ``Slow processes and
continuing-current candidates'' (main text), these flashes are
continuing-current candidates only: positive strokes are also accompanied by
extensive in-cloud discharges, which produce light of similar duration, and
the PV signal alone cannot separate the two.

\section*{Supplementary Movies}
Supplementary Movies 1--3 are provided as ancillary files with this arXiv
record.

\noindent\textbf{Supplementary Movie 1.} Flash of Figs.~2 and~4: event-camera
frames with the PV waveform and the ALDIS/BLIDS events within \qty{60}{\km},
on the camera-clock axis from 50 to \qty{400}{\ms}.

\noindent\textbf{Supplementary Movie 2.} Flash of Fig.~5: event camera, PV,
ALDIS/BLIDS and MTG-LI from 0 to \qty{450}{\ms}. Between 278 and
\qty{290}{\ms} the movie slows down 16 times and shows ON events in
non-overlapping \qty{0.25}{\ms} windows.

\noindent\textbf{Supplementary Movie 3.} Flash of Supplementary Fig.~3: event
camera and PV from 0 to \qty{500}{\ms} (no ALDIS/BLIDS data for this flash).

\clearpage
\providecommand{\url}[1]{\texttt{#1}}
\providecommand{\ncdoi}[1]{}

\end{document}